\documentclass{aa}

\usepackage{graphicx}
\usepackage{subcaption}
\usepackage{txfonts}
\usepackage{siunitx}
\usepackage{multirow}
\usepackage{makecell}
\usepackage{float}
\usepackage{color}
\usepackage{url}
\usepackage{orcidlink}
\def\Mjup{\hbox{$\thinspace M_{\mathrm{Jup}}$}}
\def\Msun{\hbox{$\thinspace M_{\odot}$}}

\def\kms{\hbox{$\thinspace {\mathrm{km\,s^{-1}}}$}}
\def\ms{\hbox{$\thinspace {\mathrm{m\,s^{-1}}}$}}

\def\starHD{HD~102272\thinspace}

\begin{document}

  \title{Tracking advanced planetary systems (TAPAS) with HARPS-N}

   \subtitle{IX. On the number of planets orbiting HD 102272}

   \titlerunning{TAPAS IX. On the number of planets orbiting HD 102272}
   \authorrunning{A. Niedzielski et al.}

\author{
  A.~Niedzielski\,\orcidlink{0000-0002-0587-8854}\corrauth{Andrzej.Niedzielski@umk.pl}\inst{1}
  \and D.~Srivastava\,\orcidlink{0009-0009-1630-4643}\inst{1}
  \and S.~Ali\,\orcidlink{0009-0001-5585-9280}\inst{1}
  \and A.~Wolszczan\,\orcidlink{0000-0003-1915-5670}\inst{2}
  \and E.~Villaver\,\orcidlink{0000-0003-4936-9418}\inst{3}
}

\institute{
            Institute of Astronomy, Faculty of Physics, Astronomy and Applied Informatics, Nicolaus Copernicus University in Toru\'n, Grudziadzka 5, 87-100 Toru\'n, Poland
\and
            Department of Astronomy and Astrophysics, Pennsylvania State University, 525 Davey Laboratory, University Park, PA 16802, USA
\and
            Instituto de Astrofísica de Canarias, 38200 La Laguna, Tenerife, Spain
            }

\date{Received 24 July 2026 / Accepted dd December 2026}

  \abstract
   {}
{The aim of this paper is to present an updated, in-depth radial-velocity (RV) analysis and dynamical orbital solutions for the solar-mass, low-metallicity, evolved star HD 102272. The star was previously reported to host at least one planet, HD 102272 b, in a 128.5\,d orbit.}
{This work is based on precise RV measurements spanning over 15 years that were collected with the Hobby--Eberly Telescope High Resolution Spectrograph (HRS) and the High Accuracy Radial velocity Planet Searcher (HARPS) at the 3.6\,m telescope of the European Southern Observatory at La Silla. We employed \texttt{rebound} to investigate the dynamical stability of our proposed two-planet system, taking into account the additional data. We used Gaussian process analysis to investigate stellar activity as a possible source of the observed RV variations. We also present our attempts to model the host star's non-radial oscillations using the HARPS data. Furthermore, we searched for evidence of magnetic activity in the star through Zeeman broadening.}
{We find a consistent 128.5-day periodic signal in the RVs and propose a planet as the most likely explanation for this signal. We further present evidence of another candidate companion in a 1824\,d orbit. Our non-radial oscillation models reproduce the observed RV amplitude, but the chromatic index (CRX) amplitudes predicted from the synthetic spectra do not match those measured in the HARPS spectra. We present variations in the difference between the line widths of Fe\,{\sc i}~$\lambda$6842.7\,\AA\ and $\lambda$6810.3\,\AA\ ($\Delta{\rm Fe}$) as a possible indicator of magnetic activity, based on its observed correlation with the RVs and other activity indicators in our data. Finally, we show that RV chromaticity (i.e. a correlation between the RV and CRX) is more common among giant stars than among M dwarfs.}
   {}


   \maketitle
   \nolinenumbers

\section{Introduction}

The discovery of the first planetary system around another star \citep{Wolszczan1992} and the first planet orbiting a solar-type star \citep{1995Natur.378..355M} revealed two unexpected types of planetary systems: one consisting of terrestrial-mass planets orbiting the stellar remnant PSR 1257+12, and the other featuring a hot Jupiter orbiting 51 Pegasi. The latter was a breakthrough for exoplanet research, made possible by several decades of development of the radial-velocity (RV) technique \citep{1967ApJ...148..465G, 1973MNRAS.162..255G, 1979VA.....23..279B, 1979ApJ...228..630S, 1979PASP...91..540C,1988ASSL..144...83C, 1989Natur.339...38L, 1996A&AS..119..373B, MarcyButler1996}. Today, with over 6400 known exoplanets\footnote{\url{https://exoplanetarchive.ipac.caltech.edu/}}, we are confident that exoplanets are common \citep{2026AJ....171..317G}, at least in the Galaxy.
However, this apparent abundance of known exoplanetary systems is somewhat misleading. The known sample is biased by the limitations of the observing techniques and by the properties of the host stars. Very low-mass planets remain difficult to detect. Planets orbiting evolved or massive stars are also difficult to detect because of stellar activity or the high effective temperatures of their host stars. In contrast, hot Jupiters are intrinsically rare but are well represented among the known planets because they are easy to detect.

Planetary systems around evolved stars are an obvious choice when searching for planets around stars substantially more massive than the Sun. On the main sequence (MS), the high effective temperatures and rapid rotation of such stars result in sparse, broad spectral lines, making high-precision RV measurements aimed at detecting planetary-mass companions difficult. As they evolve into sub-giants and giants, they rotate more slowly and become cooler, thus displaying more narrow spectral lines. Furthermore, the shallow transits expected around such large stars make them less suitable targets for photometric planet searches. Nevertheless, a sample of about 150 planets around evolved red giants has been assembled through several dedicated RV surveys.

Initially missing from the sample, hot Jupiters orbiting evolved stars were also detected, beginning with Kepler-91 b \citep{2014A&A...562A.109L}. About 10$\%$ of giant stars were found to host gas-giant planets \citep{2010PASP..122..905J, 2022A&A...661A..63W}, a fraction similar to that found for MS stars \citep{2024arXiv240116451W}. The occurrence rate seems to increase with stellar mass \citep{2010PASP..122..905J, 2015A&A...574A.116R} up to about 1.9 M$_{\odot}$ and then shows a strong decrease beyond $\sim$1.9 M$_{\odot}$ \citep{2015A&A...574A.116R, 2016A&A...590A..38J,2022A&A...661A..63W}. \citet{2007A&A...475.1003H}, \citet{2010PASP..122..905J}, \citet{2017AJ....153...51W}, and \citet{2022A&A...661A..63W} demonstrated that the planet occurrence rate around giant stars also increases with stellar metallicity, as it does for giant planets orbiting MS stars. As expected, tidal interactions, which become stronger as the host stars evolve and expand \citep{2009ApJ...705L..81V}, substantially reduce the occurrence rate of giant planets in 1--12\,d orbits or less around evolved stars \citep{2025MNRAS.544.1186B}, from $0.35\pm0.05$\% for sub-giants to $0.11^{+0.06}_{-0.05}$\% for early red giants, compared to $0.49\pm0.28$\% for similar planets orbiting MS stars \citep{2010Sci...327..977B}.

Some of the planets reported around red giants have since turned out to be false positives caused by intrinsic stellar variability. The three best-studied cases are $\gamma$~Dra, Aldebaran, and 42~Dra. $\gamma$ Draconis, observed by \citet{2018AJ....155..120H} between 2003 and 2011, showed coherent, long-lived variations with a period of 702\,d, which might be interpreted as evidence of an $m\sin i = 10.7$\Mjup\ planet. However, this interpretation was not supported by RV measurements obtained between 2011 and 2017. The $m\sin i = 6.47\pm0.53$\Mjup\ companion of Aldebaran, in a $1.46\pm0.27$\,au orbit ($P = 628.96\pm0.90$\,d, $e = 0.10\pm0.05$), was detected by \citet{2015A&A...580A..31H} using multiple RV measurements collected over a period of almost 34 years, but the planetary hypothesis was later rejected by \citet{2019A&A...625A..22R} based on additional RV measurements. \citet{2025A&A...699A.260H} showed that the previously detected \citep{2009A&A...499..935D} planetary companion of 42 Draconis was a false positive, based on photometric data from the Diffuse Infrared Background Experiment on board the Cosmic Background Explorer.

In these cases, the planetary hypothesis was rejected because the RV signal did not remain coherent over longer observing campaigns; it changed in amplitude or phase. In the case of 42~Dra, photometric data also ruled out the planetary interpretation. Such false positives also bias the occurrence rates of planets around giants derived from RV surveys. The true origin of this type of long-term RV variability in evolved red giants is not yet known.

\citet{1993ApJ...413..339H} realised that long-period, low-amplitude RV variations in red giants identified by \citet{1989ApJ...343L..21W} may originate from rotational modulation due to a surface feature, non-radial pulsations, or planetary-mass companions. \citet{1996PASP..108..839H} presented simulations showing that spectral-line-bisector (BIS) variations could be used to distinguish Doppler shifts from non-radial oscillations (NROs), provided that a high resolving power ($R > 100\,000$) and a high signal-to-noise ratio (S/N $> 500$) are achieved.

Oscillatory convective modes \citep{2015MNRAS.452.3863S}, proposed to explain the long secondary periods observed in luminous red giants \citep{1999IAUS..191..151W}, have been suggested as a cause of such long-period RV variations \citep{2018AJ....155..120H, 2019A&A...625A..22R}. Recently, \citet{2024A&A...689A..91S} developed a code that simulates the effect of NRO on high-resolution spectra and applied it to the analysis of a brown dwarf orbiting the cluster giant NGC 4349 No. 127.

The planetary-mass companion to the red giant HD 102272 was reported by \citet{Niedzielski2009a}, and the possible presence of another, more distant planetary-mass object in the system was also suggested. The original preliminary two-planet solution was found to be dynamically unstable over long timescales by \citet{Antoniadou2016}, although possible stable configurations were also identified. Here we present the results of a new, more in-depth analysis based on a substantially larger set of RV observations obtained with the Hobby--Eberly Telescope (HET; \citealt{Ramsey1998}) and its High-Resolution Spectrograph (HRS; \citealt{Tull1998}), archival High Accuracy Radial velocity Planet Searcher (HARPS) data from \citet{2024AandA...683A.125P}, and updated estimates of the stellar mass.

\section{Stellar parameters}

The star HD 102272 (BD+14 2434, TYC 870-114-1) belongs to the sample studied within the PennState--Toru\'n Planet Search \citep{Niedzielski2007, Niedzielski2008, NiedzielskiWolszczan2008}.
A detailed description of its atmospheric parameters can be found in \citet{Zielinski2012}: $T_{\rm eff} = 4908\pm35$\,K, $\log g = 3.07\pm0.12$, and [Fe/H] $= -0.26\pm0.08$. These values are in very good agreement with those reported by other authors \citep{Mortier2013, 2024AandA...683A.125P}.
Updated estimates of the stellar mass, radius, and luminosity were adopted from \citet{Adamczyk2016}: $M = 1.01\pm0.12\,M_\odot$, $R = 8.0\pm2.1\,R_\odot$, and $\log L/L_\odot = 1.63\pm0.12$. Our mass estimate is almost identical to that of \citet{Mortier2013}. The luminosity and radius estimates are in excellent agreement with those of \citet{2018AandA...616A...1G}.
Given the stellar radius and the projected rotational velocity estimate of \citet{Adamow2014}, $v\sin i = 2.1\pm0.9$\kms, the face value of the maximum rotational period of HD 102272 is $193\pm98$\,d.
The stellar mass and luminosity estimates imply a p-mode oscillation period of about five hours, with an amplitude of about 10\,m\,s$^{-1}$ and a photometric amplitude of 0.3 mmag in the $V$ band \citep{KjeldsenBedding1995}.

\section{Data}

\subsection{Observations}\label{observations}

\begin{figure}
   \centering
  \includegraphics[width=0.5\textwidth]{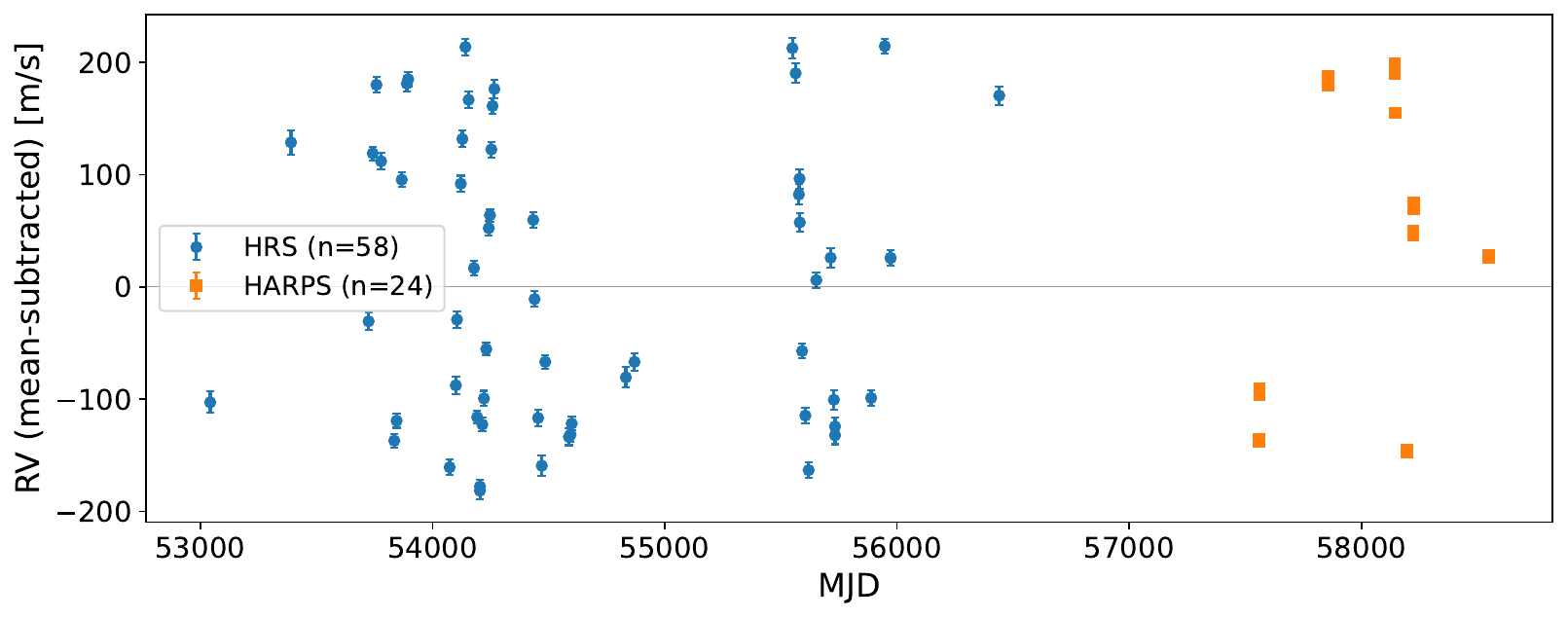}
   \caption{Combined RV time series for \starHD with data from HRS (58 epochs) and HARPS (24 epochs).}
   \label{Timeseries}
\end{figure}

The spectroscopic observations presented in this paper were obtained with the 9.2\,m HET and its HRS, which operated in queue-scheduled mode \citep{Shetrone2007}.
A total of 40 HRS epochs were obtained over 1827\,d between February 2004 and February 2009 (season 1), followed by 18 additional epochs over 890\,d between December 2010 and May 2013 (season 2). The HRS data used in this work are presented in Table \ref{HET/HRS_data}.

Two additional epochs were obtained with HARPS for the Northern hemisphere (HARPS-N) as part of the TAPAS project in December 2017 and January 2018. As the HARPS-N observations were not continued and 24 HARPS epochs covering the same observing season became available, the two HARPS-N epochs were ultimately excluded from the analysis.

We also used observations from the HARPS public archive presented by \citet{2024AandA...683A.125P}. This third season comprises 24 RV epochs obtained over 989\,d between June 2016 and March 2019 (season 3).

\subsection{HRS data}

The HRS spectra were reduced using standard \texttt{IRAF} procedures. All HRS RV and BIS measurements were obtained using the I$_2$ gas-cell technique \citep{MarcyButler1992, Butler1996}. The application of this technique to HRS data is described in detail by \citet{Nowak2012} and \citet{Nowak2013}. The BIS measurements were obtained from the same spectra as those used for the RV measurements. The iodine lines were removed by dividing each spectral order by the corresponding iodine flat-field spectrum, which was shifted to match the I$_2$ lines in the stellar spectrum \citep{2005AandA...442..775M} following the procedure described in Sect. 3.1 of \citet{Nowak2013}. Differences between the instrumental profiles of the flat-field and stellar exposures were not modelled. The BIS variations were then computed from the bisector of the cross-correlation function (CCF) obtained by correlating the cleaned spectra with a numerical line mask \citep{Nowak2012, Nowak2013}.

The HRS RVs for this star were not published in \citet{Niedzielski2009a}. The RVs used and presented here are not identical to those reported in that paper, as they were recomputed using the \texttt{ALICE} code by \citet{Nowak2012} and \citet{Nowak2013}, whose authors provide a detailed description of the procedure. The 58 HRS epochs have a mean RV uncertainty of $7 \ms$. The amplitude of the observed RV signal is therefore more than 50 times greater than the typical RV uncertainty.

The BIS is a measure of spectral-line asymmetry, which can arise from line blending, surface features (such as dark spots), oscillations, pulsations, and granulation (its properties are discussed by \citealt{2005PASP..117..711G}). It has proved to be a powerful tool for detecting star spots and background binaries \citep{2001A&A...379..279Q, 2002A&A...392..215S}, both of which can produce RV signals that mimic the presence of a low-mass companion (further discussed by \citealt{2015MNRAS.451.2337S} and \citealt{2018MNRAS.478.4720G}). It should be kept in mind, however, that the BIS is a less sensitive activity indicator for slowly rotating giant stars such as HD 102272 \citep{2003A&A...406..373S, 2014A&A...566A..35S}.

As the Ca\,{\sc ii}~H\&K resonance lines, which are commonly used as indicators of stellar activity, are too weak to be useful in HRS spectra of red giants, we used an independent activity indicator: the H$\alpha$ index derived from the HRS red spectra. This index is based on the approach presented by \citet{2012A&A...541A...9G} and \citet{2013ApJ...764....3R}, and references therein, and follows the procedure described in detail by \citet{2013AJ....146..147M}.

All HRS activity indicators, namely the BIS and the H$\alpha$ index, were computed at the same epochs and from the same spectra as the RV measurements. Subtle effects, such as variations in the instrumental profile, were not accounted for in these measurements. Since HRS is not a temperature- or pressure-stabilised instrument, its measurements may be affected by instrumental effects that are presumably not present in the RV measurements. The H$\alpha$ line is also relatively weak in K giants and prone to instrumental effects. To monitor such effects, we also measured a similar index based on the Fe\,{\sc i}~$\lambda$654.6239\,nm line, which is insensitive to stellar activity.

\subsection{HARPS data}

The 24 HARPS observations were retrieved from the public HARPS archive \citep{2024AandA...683A.125P} and reduced locally using the \texttt{serval} pipeline \citep{2018AandA...609A..12Z}. This yielded RV measurements together with a comprehensive set of activity indicators obtained using both the HARPS Data Reduction Software (DRS) and \texttt{serval}. The DRS indicators include the full width at half maximum (FWHM), contrast, and BIS, while those provided by \texttt{serval} include the chromatic index (CRX), differential line width (dLW), and H$\alpha$ index. We refer the reader to \citet{2018AandA...609A..12Z} for a detailed description of these indices.
We also calculated a Mount-Wilson-like $S_{\rm HK}$ index using the \texttt{serval}-reduced HARPS spectra.

The HARPS data are considerably more precise than the HRS data, with a mean RV uncertainty typically below 2\,m\,s$^{-1}$. Consequently, the observed RV signal appears even stronger relative to the measurement uncertainties.
The HARPS BIS measurements are not directly comparable to those obtained with HRS, as the two sets of measurements are defined differently and derived using different instruments and spectral-line lists. They should therefore be considered separately. The same applies to the H$\alpha$ indices.

\begin{figure}
   \centering
 \includegraphics[width=0.4\textwidth]{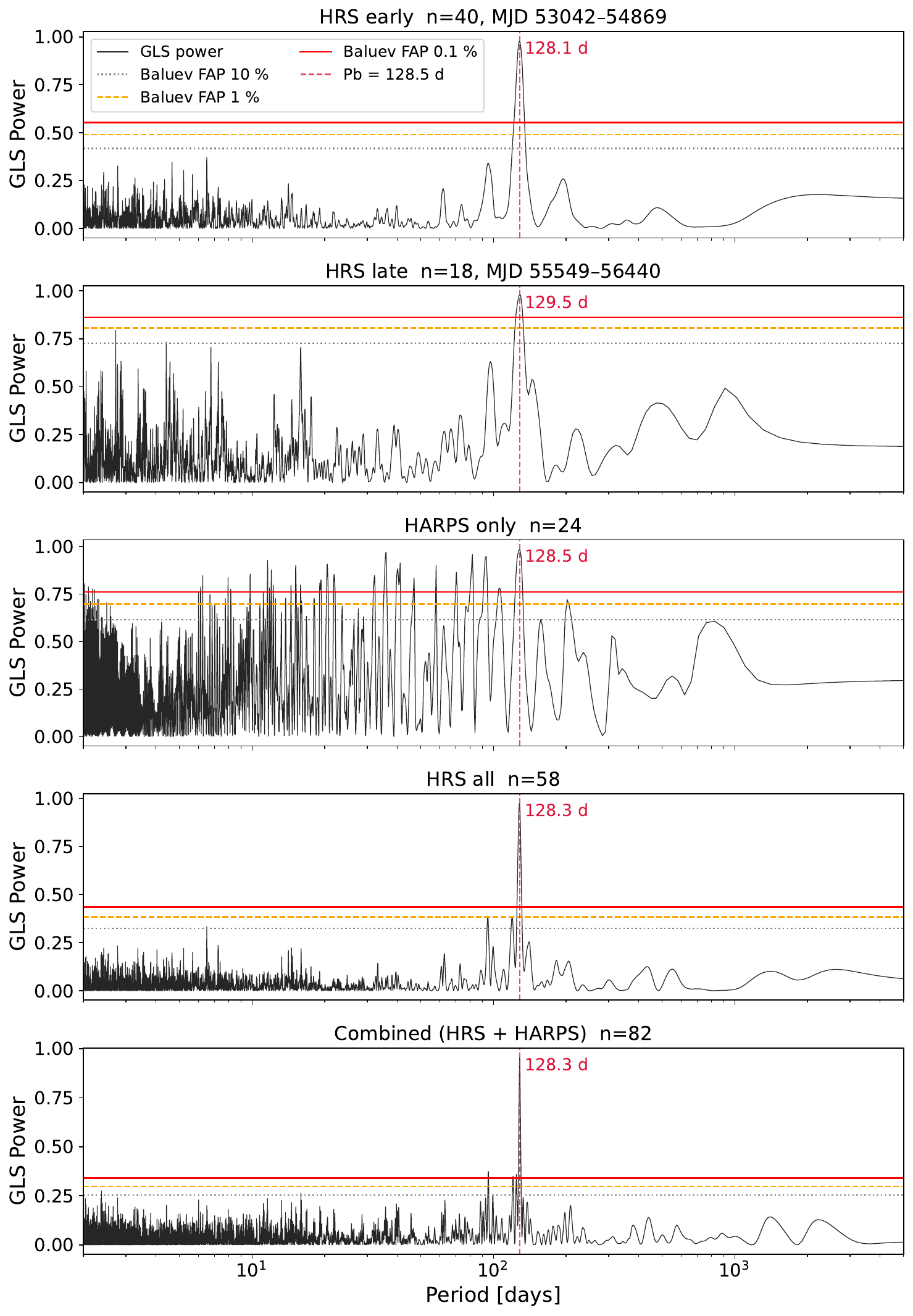}
   \caption{Combined GLS periodogram for \starHD RVs.
The top panel shows GLS for season 1 of the HRS data. The second one is for season 2 of the HRS data. The third one is for the HARPS data alone. GLS for all HRS data combined is presented in the fourth panel, while the last, bottom one shows GLS for all data combined.
    The 128\,d period appears dominant in each distribution.
   }
   \label{Periodogram-sample}
\end{figure}

\subsection{The RV sample summary}

The combined RV time series are shown in Fig.~\ref{Timeseries}. For display purposes only, an inverse-variance-weighted mean has been subtracted from each dataset. The orbital analysis described in Sect.~\ref{rv_model}, however, did not use mean-subtracted velocities. Instead, it included a separate zero-point offset for each instrument as a free parameter, which was marginalised over during the fit. All three distinct observing seasons are clearly visible.

The RV variations have similar amplitudes in all three seasons: 395, 378, and 345\,m\,s$^{-1}$, respectively. This similarity suggests that the observed RV variations are persistent and have been present throughout the 15-year observing baseline. Their amplitudes are approximately 35--40 times greater than the estimated amplitude of the p-mode oscillations, while their period is about 600 times longer than the $\sim$5-hour p-mode period. Furthermore, periodogram analysis reveals a periodicity of $\approx$128\,d in each of the three seasons considered separately, as well as in the combined dataset. This periodicity produces the strongest peak in the generalised Lomb--Scargle (GLS; \citealt{2009A&A...496..577Z}) periodograms (Fig.~\ref{Periodogram-sample}).
We considered a periodogram peak significant if its false alarm probability (FAP) is below 0.1\%. In all figures showing periodograms, the horizontal lines indicate the 10\%, 1\%, and 0.1\% FAP levels. These levels were calculated analytically following \citet{2008MNRAS.385.1279B}.
The observing cadence of the data presented here is very sparse, with observations typically separated by 2--6 weeks. Consequently, the p-mode oscillations are not resolved by our observations and contribute to the additional RV noise, or jitter.

\begin{figure*}[t]
\centering
\begin{subfigure}{0.48\textwidth}
\centering
\includegraphics[width=0.8\textwidth]{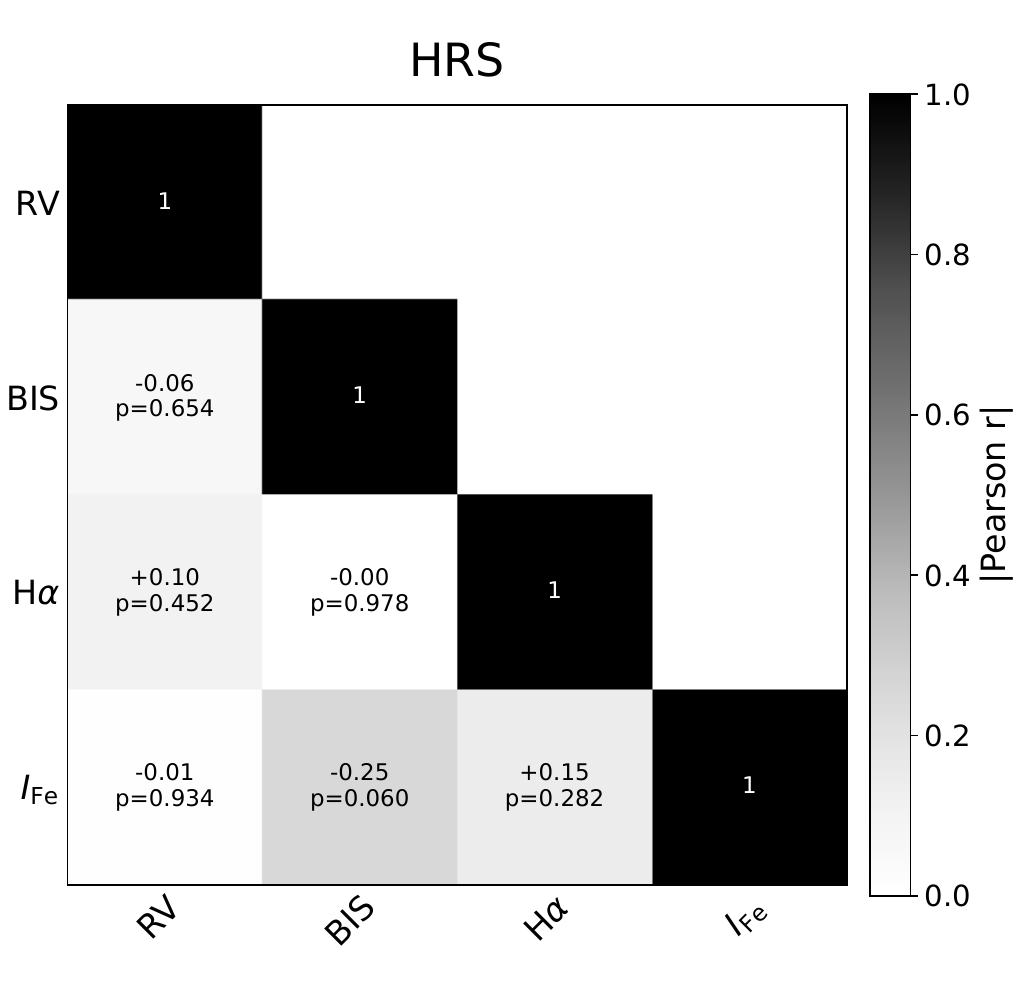}
\label{fig:activity_matrix_HET}
\end{subfigure}
\hfill
\begin{subfigure}{0.48\textwidth}
\centering
\includegraphics[width=0.8\textwidth]{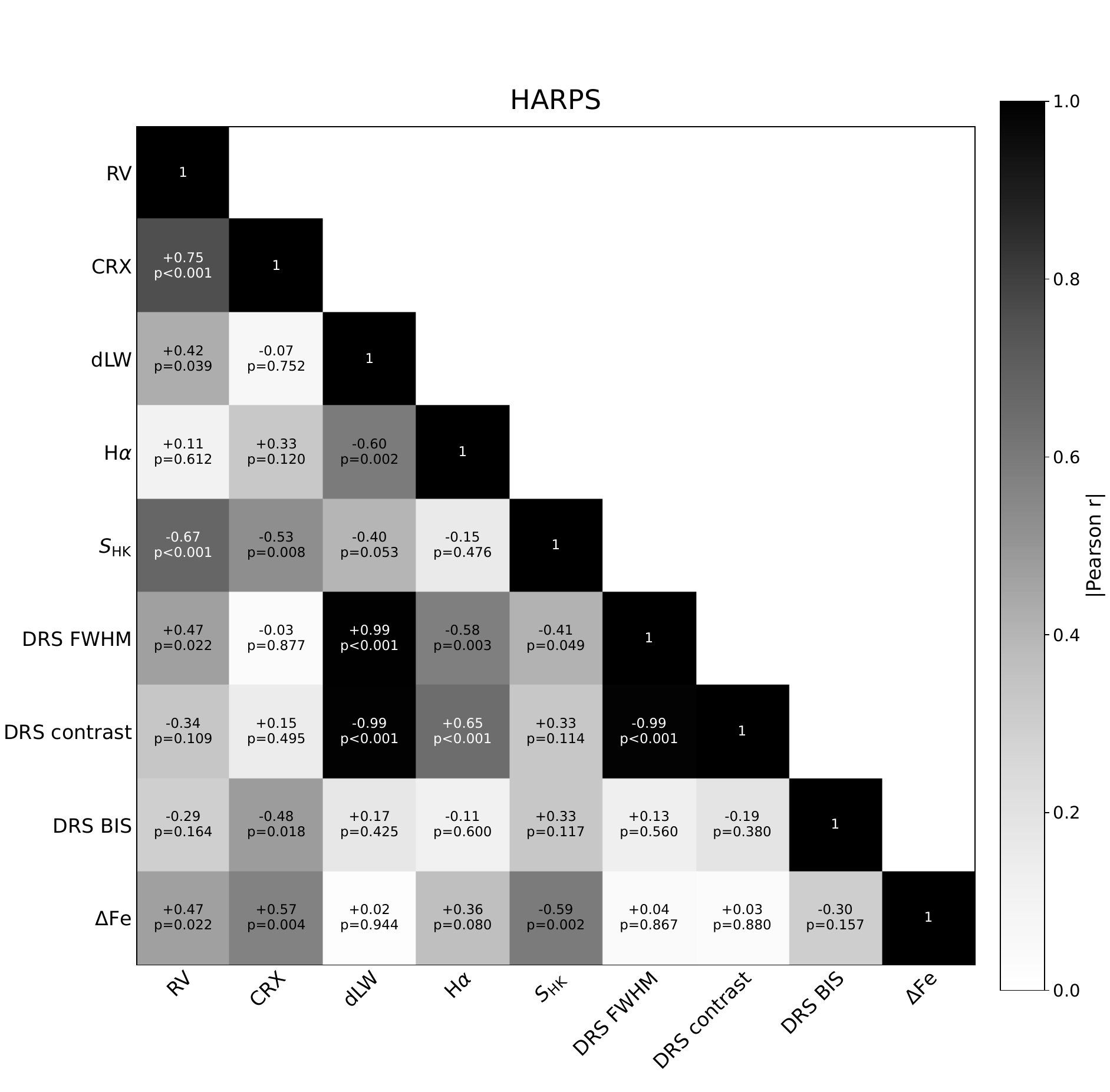}
\label{fig:activity_matrix_HARPS}
\end{subfigure}

\caption{Correlation matrices of parameters from HRS and HARPS. $\Delta{\rm Fe}$ will be introduced in Sect. \ref{S_activity}.}
\label{fig:activity_matrix}
\end{figure*}

\subsection{Activity indicator summary}

In Fig.~\ref{fig:activity_matrix}, we present a summary of the activity-indicator analysis.
None of the HRS activity indicators (left panel of Fig.~\ref{fig:activity_matrix}) suggests that stellar activity has an influence on the RV measurements obtained with this instrument (BIS: $r=-0.06$, $p=0.65$; H$\alpha$: $r=+0.10$, $p=0.45$; Fe: $r=-0.01$, $p=0.93$). We adopted $p<0.02$ as the threshold for a statistically significant Pearson correlation, while recognising the limitations imposed by the small sample size. Furthermore, the GLS periodograms shown in Fig.~\ref{fig:het_diagnostic_periodograms} reveal no periodicity in the HRS activity indicators that is similar to the one detected in the RV data.
The picture is more complex for the HARPS observations (right panel of Fig.~\ref{fig:activity_matrix}). The RV measurements show no statistically significant correlation with the DRS BIS ($r=-0.29$, $p=0.164$, consistent with the HRS results), DRS FWHM ($r=+0.47$, $p=0.022$), or contrast ($r=-0.34$, $p=0.109$). The \texttt{serval} indices show no correlation between RV and H$\alpha$ ($r=+0.11$, $p=0.612$), again consistent with the HRS results. The correlation between RV and dLW is also statistically insignificant ($r=+0.42$, $p=0.039$). On the other hand, \texttt{serval} reveals a statistically significant positive correlation between RV and CRX ($r=+0.75$, $p<0.001$), as well as a significant anti-correlation with the calcium-line index $S_{\rm HK}$ ($r=-0.67$, $p<0.001$).
We also find very strong, nearly perfect correlations between \texttt{serval} dLW, DRS FWHM, and DRS contrast, as well as between DRS FWHM and DRS contrast ($|r|=0.99$, $p<0.001$), consistent with the findings of \citet{2018AandA...609A..12Z}. We discuss the $\Delta$Fe index in Sect.~\ref{S_activity}. The data underlying all the correlations quoted in this section and in Sect.~\ref{S_activity} are shown in Fig.~\ref{fig:activity_scatter}.

\begin{figure}
   \centering
   \includegraphics[width=0.4\textwidth]{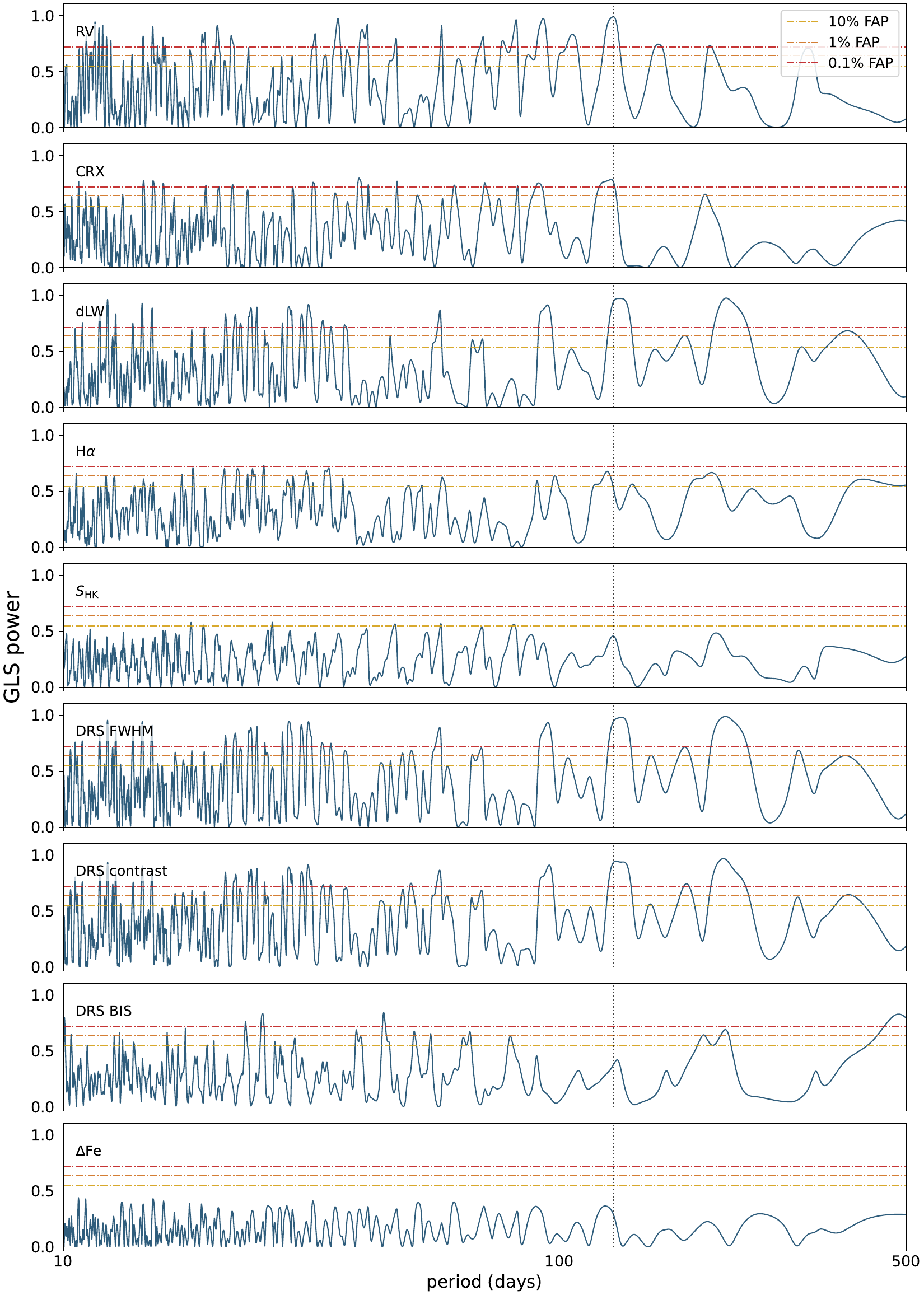}
   \caption{GLS periodograms of the HARPS RV and spectroscopic diagnostics for the 24 HARPS epochs. The vertical dashed line marks the RV peak at $P = 128.50$\,d.}
   \label{fig:harps_diagnostic_periodograms}
\end{figure}

We computed GLS periodograms for the 24 individual HARPS epochs (without nightly binning), using the locally reduced \texttt{serval} RV, CRX, dLW, and H$\alpha$ measurements, our HARPS-derived Mount-Wilson-like $S_{\rm HK}$ index, and the FWHM and contrast measurements from HARPS DRS. The results are shown in Fig.~\ref{fig:harps_diagnostic_periodograms}. The RV periodogram has its strongest peak at $128.50$\,d. Several activity indicators also show significant power at this period: CRX, dLW, FWHM, and CCF contrast all exhibit power near $128.50$\,d above the 0.1\% FAP level. However, their strongest peaks do not all coincide exactly with the RV period: CRX has its strongest peak near $39.5$\,d, while dLW, FWHM, and contrast peak near $214$--$217$\,d. Neither H$\alpha$ nor $S_{\rm HK}$ shows significant GLS power at the RV period in this 24-epoch HARPS subset. We also performed a bootstrap analysis involving $10^5$ random permutations of the 24 epochs. This yielded FAP values below $10^{-5}$ at 128.5\,d for the RV, dLW, FWHM, and contrast measurements, and $7\times10^{-5}$ for CRX. Given the small number of observations (24 epochs obtained over 10 nights), these values should be regarded as optimistic and are consistent with the analytical FAP levels shown in Fig.~\ref{fig:harps_diagnostic_periodograms}. We note the nearly identical shapes of the GLS periodograms for dLW, DRS FWHM, and DRS contrast, consistent with their nearly perfect correlation.

\subsection{HARPS activity indicators}
\label{sec:activity_gp}

Both dLW and CRX show significant power at the 128.5\,d RV period, although their strongest peaks occur near 217\,d and 39.5\,d, respectively. Therefore, an activity origin of the RV signal must be taken seriously. H$\alpha$ shows no significant power at the RV period, but we included it in the Gaussian process (GP) analysis as well.

If activity is the cause of the RV signal, then the RVs and the indicators should be driven by one shared underlying process (i.e. the same stellar surface phenomenon manifesting itself in different measurements). Following \citet{Rajpaul2015}, we described this underlying process using a single latent function $G(t)$, which was modelled as a GP with a quasi-periodic covariance (Eq. \ref{eq:kernel}). Therefore, we fitted the RVs and the indicators together using one shared GP. This was done to check whether the GP alone can account for the RVs or whether the RVs also require a 128.5\,d sinusoid, which a planet can produce but stellar activity cannot:

\begin{equation}
    k(t,t') = \exp\!\left[-\frac{(t-t')^2}{2\tau^2}
    -\frac{\sin^2\!\big(\pi(t-t')/P_\mathrm{GP}\big)}{2 w^2}
    \right]
    \label{eq:kernel}
.\end{equation}
Here, $k(t,t') \equiv \mathrm{Cov}[G(t),G(t')]$ describes the covariance of the latent activity function between two epochs (i.e. how strongly the activity at times $t$ and $t'$ is correlated). The parameter $P_\mathrm{GP}$ is the recurrence timescale of the surface variability (without specifying whether it is due to rotation, NRO, granulation, etc.).
We required it to fit all the relevant observables simultaneously:
\begin{equation}
    y_j(t) = C_j + a_j\,G(t) + b_j\, \dot G(t),
    \quad j\in\{\mathrm{RV,CRX,dLW,\mathrm{H\alpha}}\}
    \label{eq:rajpaul}
,\end{equation}
where the derivative term allows each observable to respond to the activity with its own amplitude and phase. We then compared this activity-only model with an otherwise identical model in which we added a sinusoid to the RV component with a period of $P_b = 128.5$\,d (given that $e_b \approx 0.03$ in Sect. \ref{rv_model}, a circular approximation is appropriate).

The two models were ranked using their Bayesian evidences $\mathcal{Z}$, calculated with \texttt{dynesty} \citep{2020MNRAS.493.3132S}, a dynamic nested-sampling algorithm. The difference $\Delta\ln\mathcal{Z} = \ln\mathcal{Z}_\mathrm{GP+128.5\,d} - \ln\mathcal{Z}_\mathrm{GP\,only}$ gives us a good indication of how strongly the data favour the model with the planet over the model without it; a positive value favours the model with the planet, and the larger it is, the stronger the preference. As a rough guide, $\Delta\ln\mathcal{Z} \gtrsim 2.5$ and $\gtrsim 5$ correspond to moderate and strong evidence, respectively \citep{Trotta2008}. Also, because the evidence marginalises over the entire prior volume, it automatically penalises the sinusoid (or planet) model for its two additional free parameters (amplitude $K$ and phase). Thus, a positive $\Delta\ln\mathcal{Z}$ is obtained only when the 128.5\,d term genuinely improves the fit, rather than simply because the added sinusoid gives the model more freedom to absorb noise.

\begin{figure}
    \centering
    \includegraphics[width=0.85\columnwidth]{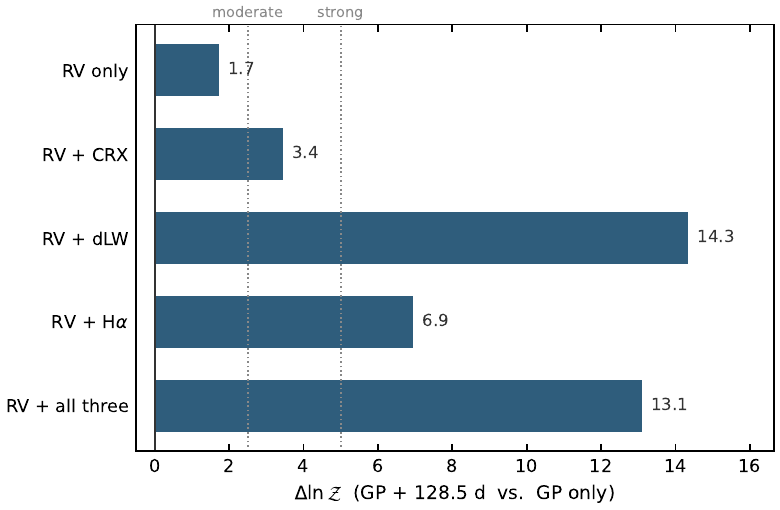}
    \caption{Bayesian evidence difference $\Delta\ln\mathcal{Z} = \ln\mathcal{Z}_\mathrm{GP+128.5\,d} - \ln\mathcal{Z}_\mathrm{GP\,only}$ between the joint RV--activity GP model including the 128.5\,d sinusoid and the activity-only GP model.}
    \label{fig:activity_dlnz_gp}
\end{figure}

The results in Fig.~\ref{fig:activity_dlnz_gp} show that, for the RVs alone, the comparison is inconclusive ($\Delta\ln\mathcal{Z} = 1.7$). This is understandable because, with just 24 points from 10 nights of observations, an unconstrained quasi-periodic process is flexible enough to reproduce the RVs, whatever their origin. The true, more decisive test is to include the activity indicators, as they will force $G(t)$ to behave in the same way as the stellar activity. The activity-only (GP) model becomes locked onto a GP period of $\sim$64\,d and can no longer account for the RVs. It is clear that, for dLW ($\Delta\ln\mathcal{Z} = 14.3$), H$\alpha$ ($\Delta\ln\mathcal{Z} = 6.9$), and all three activity indicators modelled together ($\Delta\ln\mathcal{Z} = 13.1$), there is a strong preference for the additional 128.5\,d term. CRX also shows a moderate preference for the 128.5\,d term ($\Delta\ln\mathcal{Z} = 3.4$). The recovered semi-amplitude, $K = 179^{+26}_{-29}$\,m\,s$^{-1}$, from the RVs alone agrees with the value for planet b obtained from the independent multi-instrument fit presented later in Table \ref{tab:nbody_params}.

Therefore, it is clear that, even when given every opportunity to explain the 128.5\,d RV variation, the stellar activity indicators failed to account for it on their own, and a separate 128.5\,d component with a planetary amplitude was required. We note, however, that, given the small number of epochs, this should be regarded as a useful check against an activity origin rather than as a validation.

\subsection{ASAS and ASAS-SN photometry}

As persistent, periodic RV variations of $\approx 400\,\mathrm{m\,s^{-1}}$ are present in our data, we examined existing long-term photometric surveys for observations of HD 102272. We found such photometric time series in ASAS 3 \citep{1997AcA....47..467P} and ASAS-SN \citep{2014ApJ...788...48S}.

In ASAS 3 \citep{1997AcA....47..467P}, we found $V$-filter observations spanning nearly 6.5 years (December 2002 to July 2009). With a baseline of 2400.63\,d, 328 data points were available for grade A and B observations. After median absolute deviation (MAD) clipping and 1-d binning, the GLS periodogram was computed using the remaining 299 data points. The mean brightness was found to be $V = 8.69 \pm 0.03$\,mag, with an rms of 0.02\,mag. Despite an adequate number of observations covering approximately 19 times the dominant RV period (128.5\,d), we did not find any significant signals in the ASAS 3 data. Figure \ref{TimeseriesASAS3} summarises the ASAS 3 analysis.

Between October 2013 and November 2018 (1858.96\,d), 1684 data points were available in the ASAS-SN \citep{2014ApJ...788...48S} $V$ filter (excluding the bb camera). These observations are roughly contemporaneous with the HARPS data presented in \citet{2024AandA...683A.125P}. After MAD clipping and 1-d binning, 481 data points remained available for further analysis using a GLS periodogram. The mean brightness was found to be $V = 8.88 \pm 0.04$\,mag, with a relatively high rms of 0.09\,mag, which can be attributed to different ASAS-SN camera configurations within the same photometric passband (Fig.~\ref{TimeseriesASASSN}).

Both periodograms reveal strong contamination by variations in seasonal observing conditions. The strongest signals in the ASAS 3 periodograms fall well within the range of yearly observational aliases (330--360\,d). In ASAS-SN, the strongest signal is long-term and presumably of instrumental origin. Despite having the highest GLS power, each alias peak remains well within the FAP levels. Nonetheless, we pre-whitened the data for these primary signals in each dataset and also present the periodograms of the residuals. The strongest signal in the ASAS 3 $V$ filter can be modelled with an amplitude of about 0.005\,mag, while for the strongest signal in ASAS-SN, the amplitude of the fitted sinusoid is 0.02\,mag, which sets limits on the putative spot size.

In addition, we mark the lunar monthly and half monthly alias ranges in each periodogram, which are also consistently observed in ASAS datasets. From our photometric analysis, we conclude that no significant periodicity was found similar to that present in RV, resembling transits, star spots, or pulsations.

\section{Analysis and results}

\subsection{Doppler RV modelling}\label{rv_model}

In \citet{Niedzielski2009a}, we presented an analysis of 35 RV epochs spanning a period of about 1500\,d. Here, we extend this study to 82 epochs of RV observations spanning 5506\,d between February 2004 and March 2019 (nearly 15 years). These data are distributed across three observing seasons. The RV time series analysed here is presented in Fig.~\ref{Timeseries}.

\begin{figure}
   \centering
   \includegraphics[width=0.85\columnwidth]{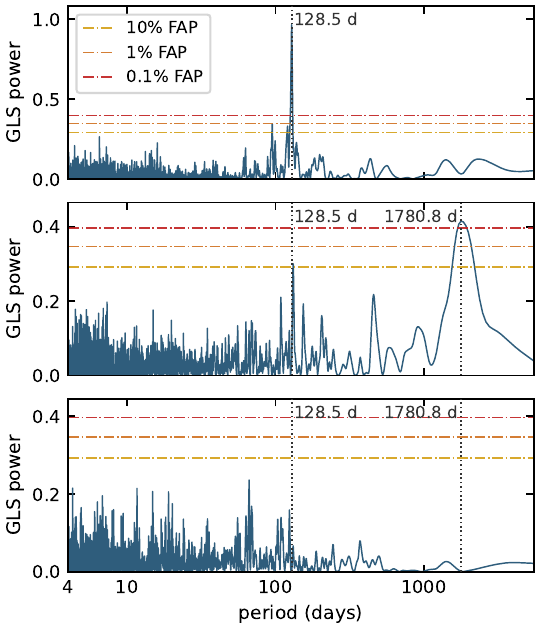}
   \caption{GLS periodograms of the RV data. The top panel shows the periodogram of the combined RV measurements. The middle panel shows the periodogram of the residuals after subtracting the best-fit Keplerian model for the dominant 128.5\,d signal. The bottom panel shows the residual periodogram after subtracting both planetary signals. No significant periodicity remains after the two-planet fit. All three panels are weighted using the same uncertainties as those adopted in the orbital fit, that is, the formal measurement errors added in quadrature to the fitted per-instrument jitter.
   }
   \label{fig:master_peridogram}
\end{figure}

The GLS periodogram of the RVs (Fig.~\ref{fig:master_peridogram}) is dominated by the 128.5\,d signal of planet b. After removing this signal, the strongest peak in the residuals lies near 1800\,d. We therefore included a second planet in the model.

To account self-consistently for gravitational planet-planet interactions, we carried out a full N-body integration of the system while simultaneously fitting the RV data. We used the \texttt{rebound} package \citep{2012A&A...537A.128R} with the IAS15 variable-step integrator \citep{2015MNRAS.446.1424R}, which conserves energy to machine precision and handles eccentric orbits without loss of accuracy.

At each likelihood evaluation, the stellar and planetary equations of motion were integrated forward from a reference epoch. Parameter estimation was performed using \texttt{dynesty} \citep{2020MNRAS.493.3132S}, a dynamic nested-sampling algorithm.

We explored a 15-dimensional parameter space comprising the stellar mass, the orbital elements of both planets expressed in the $(h,k) = (e\sin\omega, e\cos\omega)$ parametrisation (to avoid the singularity at $e=0$), offsets for the two instruments, and per-instrument jitter terms. The fit used 65 nightly binned epochs, 55 from HRS and 10 from HARPS. We used 500 live points and ran the sampling until the estimated remaining log-evidence fell below $\Delta\ln Z = 0.5$.

\begin{figure}
\centering
\includegraphics[width=0.48\textwidth]{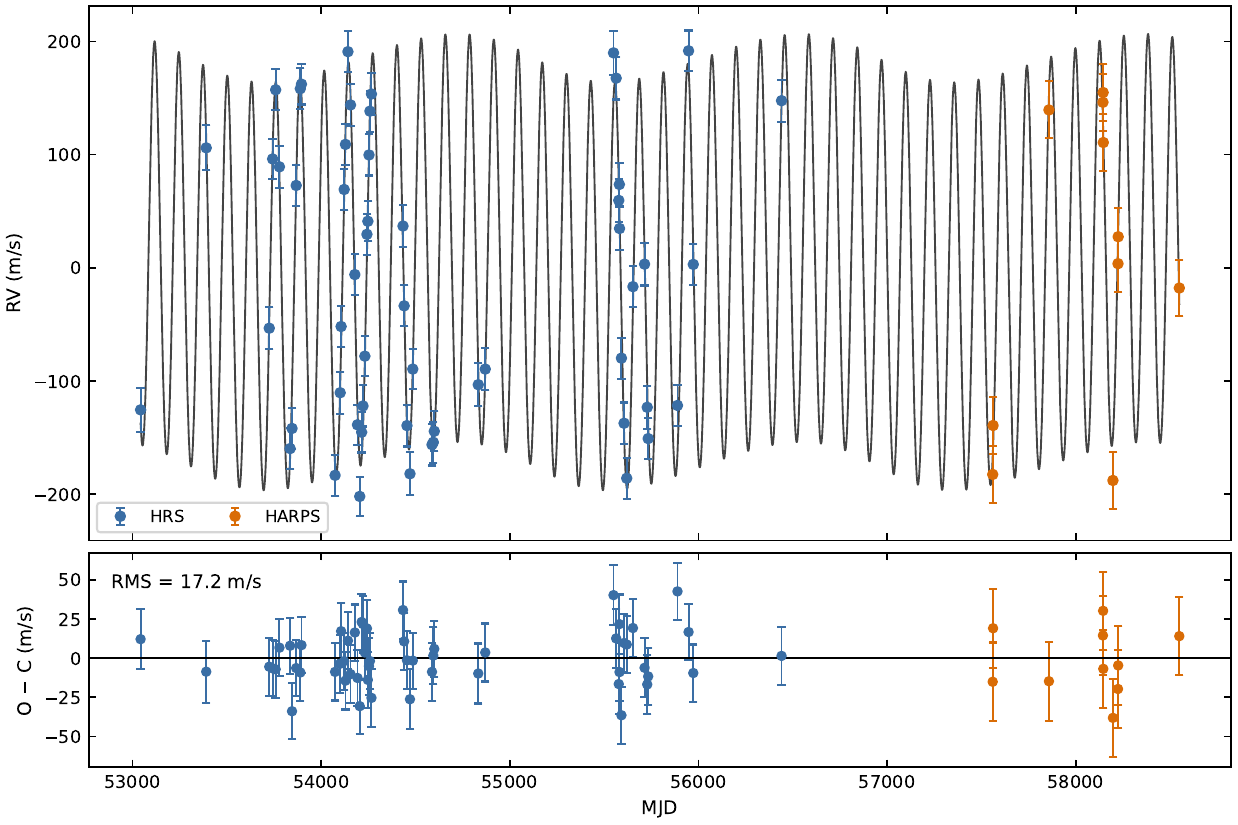}
\caption{N-body best-fit RV model and the observations. The instrument-specific zero-point offsets and jitter terms are applied and they are free parameters of the fit.}
\label{fig:rv_nbody}
\end{figure}

\begin{figure}
   \centering
   \includegraphics[width=0.33\textwidth]{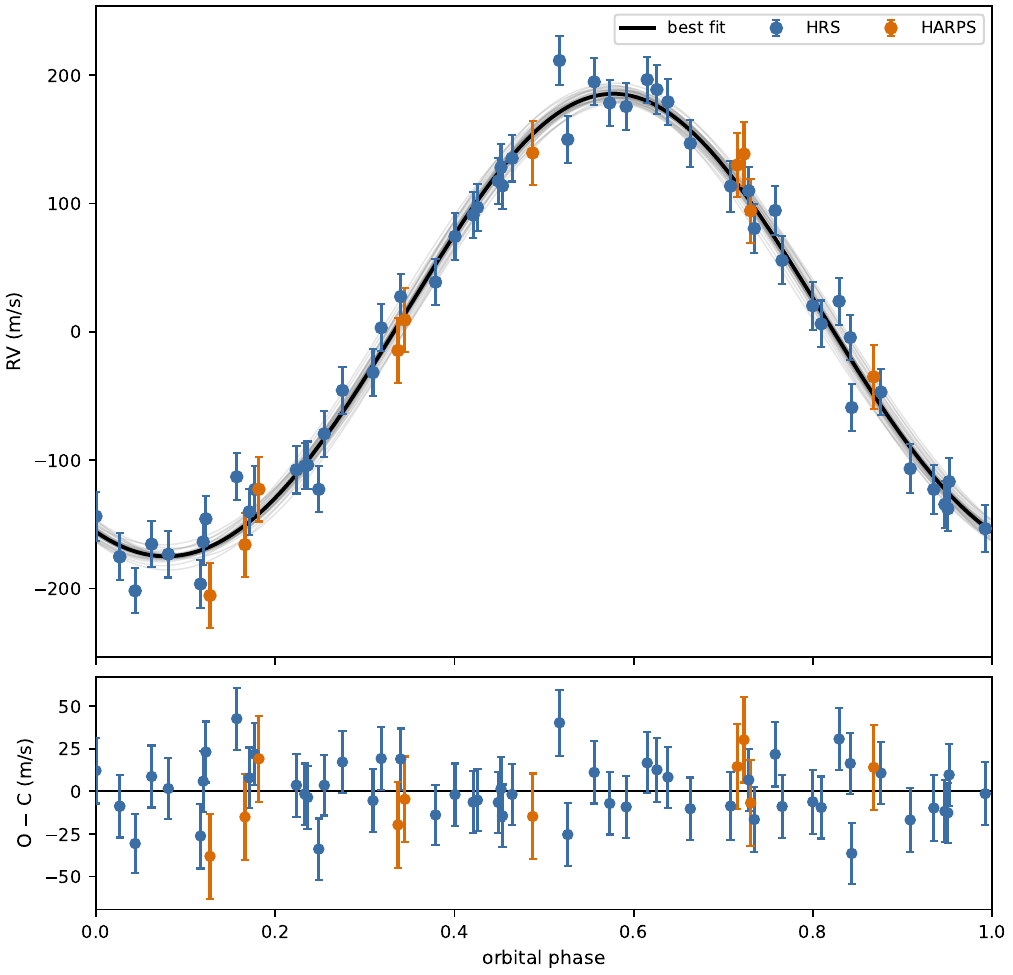}\\
   \includegraphics[width=0.33\textwidth]{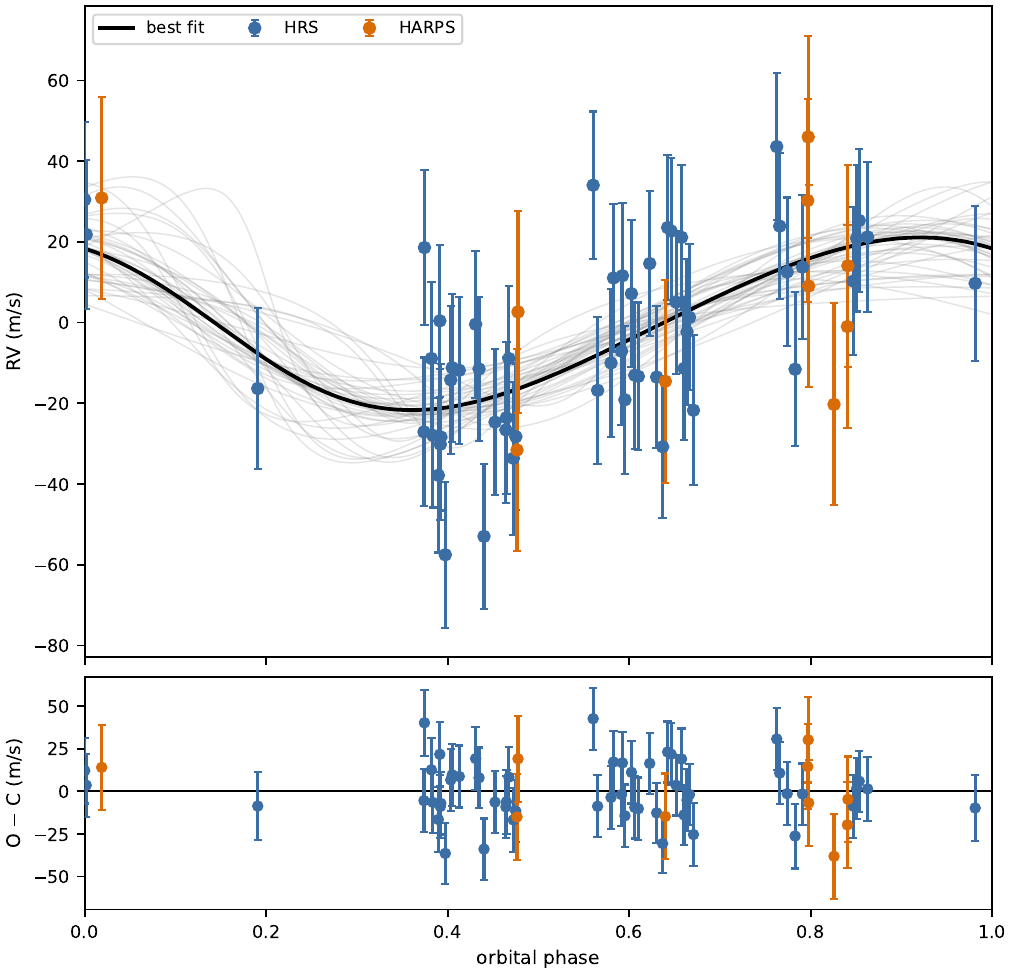}
   \caption{Phase-folded RV models for planet b (top) and planet c (bottom). Data are shown with total uncertainties (measurement $\oplus$ jitter). The solid curves are the best N-body solution and the grey lines are 50 random draws from the posterior.}
   \label{fig:rv_planet_bc}
\end{figure}

\begin{figure}
   \centering
   \includegraphics[width=\columnwidth]{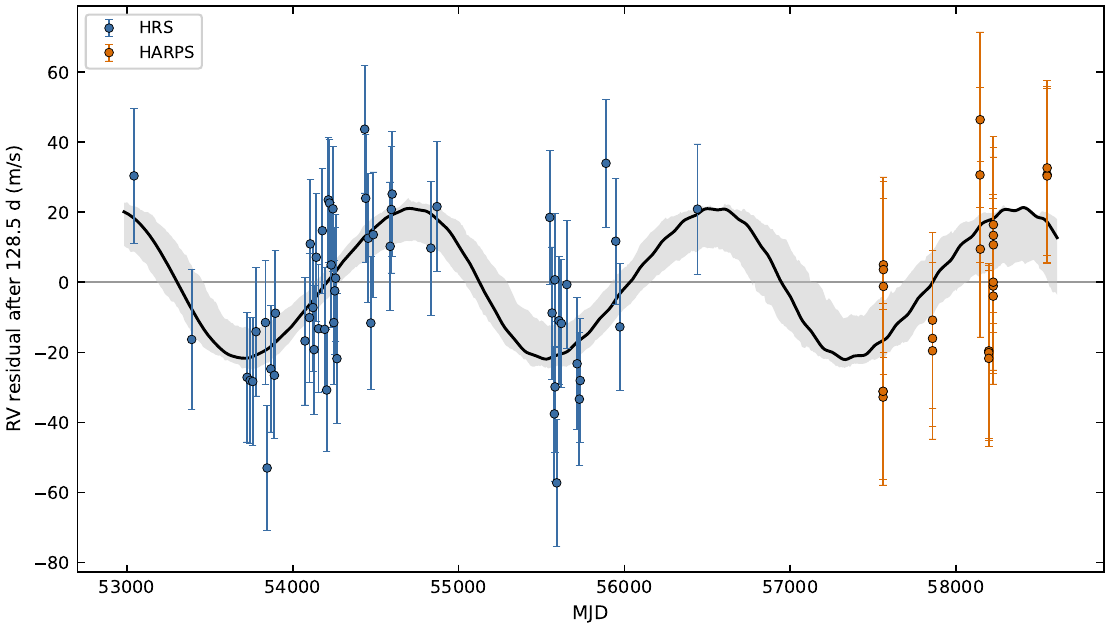}
   \caption{Time series of the RV residuals after the 128.5\,d Keplerian of planet b has been removed. The solid curve is the $\sim$1800\,d component of the solution and its 68\% posterior range is shown as the grey band. The error bars are the total uncertainties (measurement $\oplus$ jitter). The three observing seasons are separated by gaps of 680 and 1119\,d. All 24 HARPS exposures behind the 10 nightly means have been shown so that the sampling is clearly visible.
   }
   \label{fig:rv_residual_timeseries}
\end{figure}

The dynamical orbital solution is listed in Table~\ref{tab:nbody_params}. The N-body model and the data are shown in Fig.~\ref{fig:rv_nbody}. Planet b is tightly constrained: $P_b = 128.448^{+0.040}_{-0.049}$~d,
$K_b = 180.8^{+3.2}_{-3.4}$\ms, and a nearly circular orbit ($e_b = 0.031^{+0.010}_{-0.012}$), as shown in Fig.~\ref{fig:rv_planet_bc} (top). Planet c has a period of $P_c = 1824^{+115}_{-98}$~d ($\approx 5.0$~yr), which is consistent with the peak recovered in the residual periodograms in Figs.~\ref{fig:master_peridogram} and \ref{fig:keplerian_peridogram}. However, its eccentricity ($e_c = 0.23^{+0.22}_{-0.16}$) and argument of periastron remain poorly constrained because of the limited orbital phase coverage in our data, as shown in Fig.~\ref{fig:rv_planet_bc} (bottom). The corresponding residual time series is shown in Fig.~\ref{fig:rv_residual_timeseries}. The minimum masses are $m_b\sin i = 4.52 \pm 0.35$\Mjup\ and $m_c\sin i = 1.25 \pm 0.34$\Mjup, with semi-major axes of $0.50$ and $2.94$~au, respectively. The period ratio $P_c/P_b \approx 14.2$ places the system well away from any low-order mean-motion resonance.

We also compared this solution with a single-Keplerian model fitted to the same data using the same procedure. The difference in evidence is $\Delta\ln\mathcal{Z} = 1.45 \pm 0.28$, indicating weak evidence \citep{Trotta2008} (using the same scale as in Sect.~\ref{sec:activity_gp}). These data do not strongly favour the two-planet model over the single-planet model. Therefore, we present the outer signal as a candidate. Only part of its orbit is covered by the observations, and the maximum of the second observing season is defined by a single epoch (modified Julian date, MJD\,=\,56440.19), which is separated from the preceding epoch by a gap of 468\,d.

\subsubsection{Comparison with the Keplerian solution}
Figure~\ref{fig:kep_vs_nbody} compares the N-body model with the Keplerian model evaluated at the same maximum-a-posteriori parameters. The residuals show a long-period sinusoidal modulation arising from secular gravitational coupling between the two planets. This is a genuine physical effect, but it is entirely negligible at the current measurement precision. An N-body treatment is therefore physically self-consistent but makes no practical difference to the inferred orbital parameters compared with the Keplerian fit.

\subsubsection{Long-term stability}

We assessed the dynamical stability of the system using the maximum-a-posteriori orbital solution. This test was performed solely to demonstrate that the proposed fit is dynamically stable. Since the outer signal is only a candidate, this test does not provide evidence of its existence; however, an unstable solution would have conclusively ruled out the planet hypothesis. The mutual Hill separation, $\Delta = 11.6\,R_\mathrm{H}$, is well above the two-planet Hill-stability threshold of $2\sqrt{3}\,R_\mathrm{H} \approx 3.46\,R_\mathrm{H}$ \citep{1993Icar..106..247G}. All posterior samples satisfy this criterion. The time-averaged mean exponential growth factor of nearby orbits, $\langle Y\rangle \approx 2.00$, at the best-fit point indicates quasi-periodic rather than chaotic motion \citep{2000A&AS..147..205C}. The system also satisfies the angular momentum deficit stability criterion of \citet{2017A&A...605A..72L} by a large margin, with the total angular momentum deficit being less than 4.4\% of the critical value.

\begin{table}
\centering
\caption{Dynamical orbital solution for HD 102272 from nested sampling.}
\label{tab:nbody_params}
\begin{tabular}{lc}
\hline\hline
Parameter & Value \\
\hline
\multicolumn{2}{c}{\textit{Star}} \\[2pt]
$M_\star$ [\Msun]                 & $1.01 \pm 0.12$ \\[4pt]
\multicolumn{2}{c}{\textit{Planet b}} \\[2pt]
$P_b$ [d]                         & $128.448^{+0.040}_{-0.049}$ \\
$K_b$ [\ms]                       & $180.8^{+3.2}_{-3.4}$ \\
$e_b$                             & $0.031^{+0.010}_{-0.012}$ \\
$\omega_b$ [$\degr$]             & $87 \pm 20$ \\
$a_b$ [au]                        & $0.501$ \\
$m_b\sin i$ [\Mjup]               & $4.52 \pm 0.35$ \\[4pt]
\multicolumn{2}{c}{\textit{Planet c}} \\[2pt]
$P_c$ [d]                         & $1824^{+115}_{-98}$ \\
$K_c$ [\ms]                       & $21.4^{+5.9}_{-5.2}$ \\
$e_c$                             & $0.23^{+0.22}_{-0.16}$ \\
$\omega_c$ [$\degr$]             & $188^{+71}_{-90}$ \\
$a_c$ [au]                        & $2.94$ \\
$m_c\sin i$ [\Mjup]               & $1.25 \pm 0.34$ \\[4pt]
\multicolumn{2}{c}{\textit{Instrument}} \\[2pt]
$\gamma_{\rm HRS}$ [\ms]          & $22.7 \pm 3.7$ \\
$\gamma_{\rm HARPS}$ [\ms]        & $36.9^{+10.7}_{-9.5}$ \\
$\sigma_{j,{\rm HRS}}$ [\ms]      & $16.8^{+2.3}_{-1.9}$ \\
$\sigma_{j,{\rm HARPS}}$ [\ms]    & $25.0^{+11.6}_{-6.8}$ \\[4pt]
\hline
\end{tabular}
\end{table}

\subsection{Non-radial oscillations}

The dominant RV signal of HD 102272 occurs at $P \approx 128.5$\,d. The same timescale is also present in the HARPS line-shape and chromatic diagnostics. Therefore, before concluding that this signal is due to Doppler reflex motion, we examined whether the RV variability on the same timescale could be reproduced as an effect of stellar variability (i.e. NRO). A genuine orbital Doppler shift should move the entire spectrum nearly rigidly, whereas stellar surface velocity fields can produce wavelength-dependent RV shifts and line-width variations.

The HARPS data do not show a clear one-to-one confirmation of the 128.5\,d RV signal in the chromospheric periodograms, as neither H$\alpha$ nor $S_{\rm HK}$ shows significant power at that period. They do, however, show that the RV period coincides with significant power in CRX and dLW (as well as DRS FWHM and CCF contrast). This argues against a purely Doppler interpretation and motivates testing whether a surface velocity field can reproduce the coupled behaviour of RV, CRX, and dLW.

In NRO modes, the stellar surface velocity field is not spatially uniform but follows a pattern described by spherical harmonics $Y_\ell^m(\theta,\phi)$, where $\ell$ is the angular degree and $m$ the azimuthal order. For mixed modes dominated by gravity, the ratio of horizontal to radial pulsation velocity, $k \equiv v_\mathrm{h}/v_\mathrm{r}$, can be very large. Disk integration of this velocity field can shift and distort spectral lines, thereby producing an apparent RV signal. Because the strength of line formation varies with wavelength, the same surface velocity field can also generate a CRX signal. This is why NROs are relevant to HD 102272. The observed RV signal is accompanied by a positive RV--CRX relation ($r=0.75$, $p<0.001$) and by line-width diagnostics that show power near the RV period.

We tested our hypothesis using \texttt{pyoscillot}, following the work of \citet{2024A&A...689A..91S}, in which NROs were proposed as a plausible cause of the RV variation of NGC 4349 No. 127. The \texttt{pyoscillot} code generates synthetic disk-integrated spectra for a specified stellar model and pulsation geometry. We then passed these spectra through \texttt{serval} so that the synthetic RV, CRX, and dLW were measured in the same way as for the real HARPS spectra.
After exploring many modes, we adopted a single sectoral $(\ell,m)=(1,+1)$ mode, an inclination of $i=90\degr$, and $k=2410$, which was estimated from the standard low-frequency g-mode relation
\begin{equation}
  k\equiv v_\mathrm{h}/v_\mathrm{r}
    \approx {G M_\star \over \omega^2 R_\star^3},
  \qquad
  \omega = {2\pi \over P_{\rm osc}},
\end{equation}
\noindent using $M_\star = 1.01\pm0.12\,M_\odot$, $R_\star=8.02\pm2.14\,R_\odot$ from \citet{Adamczyk2016}, and
$P_{\rm osc}=128.5$\,d (matching the dominant RV period). Propagating the mass and radius uncertainties, we obtained $k=2.4^{+4.4}_{-1.4}\times10^3$. The stellar parameters used for the synthetic spectra were $T_{\rm eff}=4800$\,K, $\log g=2.5$, $[\mathrm{Fe/H}]=-0.5$, and
$v\sin i = 2.1$\,km\,s$^{-1}$. These values are grid approximations to those of \citet{Zielinski2012}. After many trials, the radial
pulsation velocity amplitude was set to $v_{\rm r}=0.175$\,m\,s$^{-1}$, and the surface was sampled using $N_\phi=48$ pulsation phases and a surface grid with $N_{\rm star}=75$. We did not include an additional temperature perturbation in this run.

\begin{figure*}
\sidecaption
\includegraphics[width=12cm]{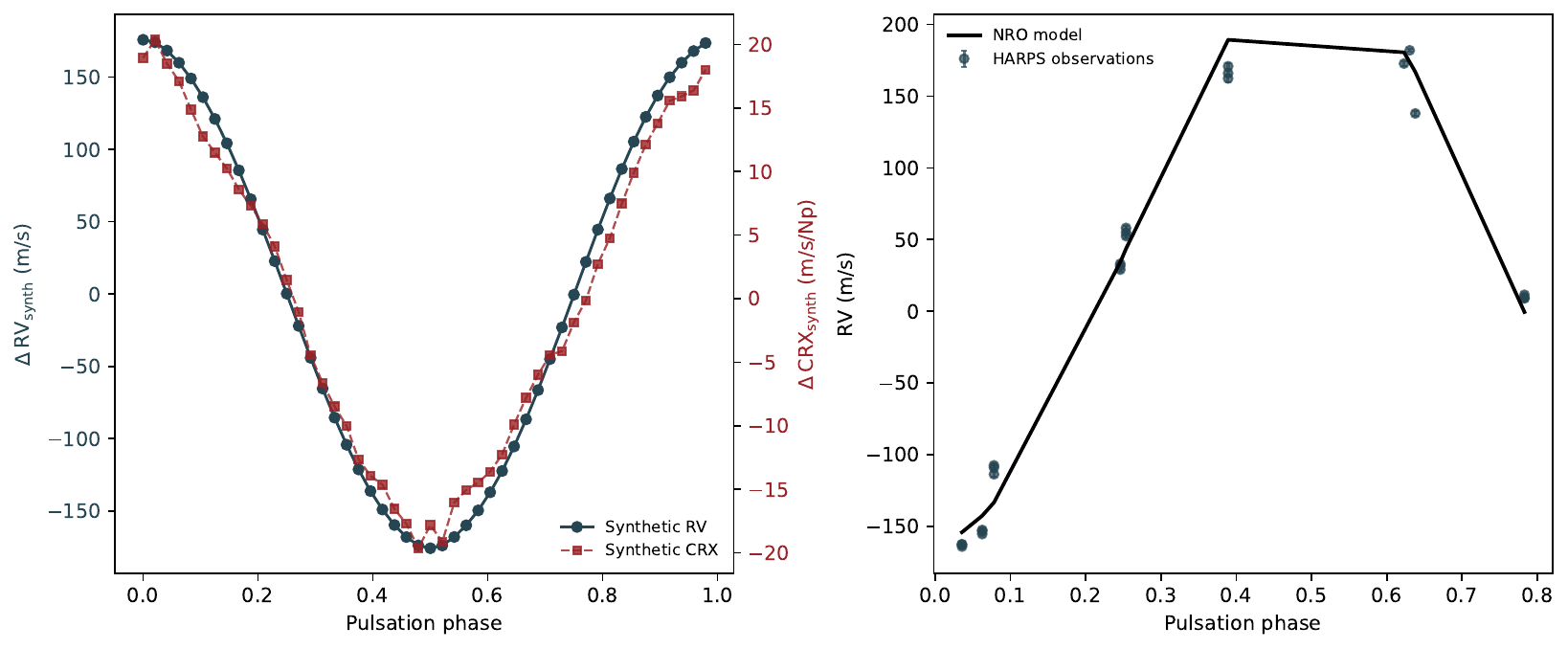}
\caption{
\textit{Left:} Synthetic \texttt{serval} RV and CRX as a function of pulsation phase for the $(\ell,m,k,i)=(1,1,2410,90\degr)$ NRO model.
\textit{Right:} Observed HARPS RVs phased with the best-fitting NRO template period, with the synthetic RV model template overplotted as a line.
}
\label{fig:nro_phase}
\end{figure*}

The synthetic RV and CRX are strongly positively correlated over the pulsation phase ($r=0.996$), consistent with the observed positive RV--CRX correlation. We then compared the synthetic phase template with the observed HARPS time series by fitting the period, phase, and offsets. The best-fitting period from the joint RV, CRX, and dLW template fit is $129.3$\,d, while an RV-only fit gives $128.15$\,d. These values are close to the observed RV GLS peak at $P\approx128.5$\,d. Although this represents a consistency check rather than an independent determination of the period, the agreement is promising, as shown in Fig.~\ref{fig:nro_phase}.

We found that the amplitude comparison was the main limitation of our best-fitting NRO model. The unscaled synthetic RV peak-to-peak amplitude is 351.7\,m\,s$^{-1}$,
close to the observed HARPS RV peak-to-peak amplitude of 346.1\,m\,s$^{-1}$.
The CRX amplitudes do not agree as well. The synthetic CRX peak-to-peak amplitude is 40.0\,m\,s$^{-1}$\,Np$^{-1}$, whereas the observed value is 83.0\,m\,s$^{-1}$\,Np$^{-1}$. Thus, the model underpredicts the CRX/RV amplitude ratio by about a factor of two.

\begin{table}
  \caption{Peak-to-peak amplitude comparison for the adopted
           $(\ell,m,k,i)=(1,+1,2410,90\degr)$ NRO model.}
  \label{tab:nro_amplitudes}
  \centering
  \begin{tabular}{lccc}
    \hline\hline
    Quantity & Synthetic (S) & Observed (O) & S/O\\
    \hline
    RV (m\,s$^{-1}$)                    & 351.7 & 346.1 & 1.02 \\
    CRX (m\,s$^{-1}$\,Np$^{-1}$)        &  40.0 &  83.0 & 0.48 \\
    dLW (m$^2$\,s$^{-2}$)               & 245.5 &  63.3 & 3.88 \\
    \hline
  \end{tabular}
  \tablefoot{Synthetic values are the raw outputs of the \texttt{pyoscillot}+\texttt{serval} calculation before any observable-specific post-processing.}
\end{table}

\begin{figure*}
\sidecaption
  \includegraphics[width=12cm]{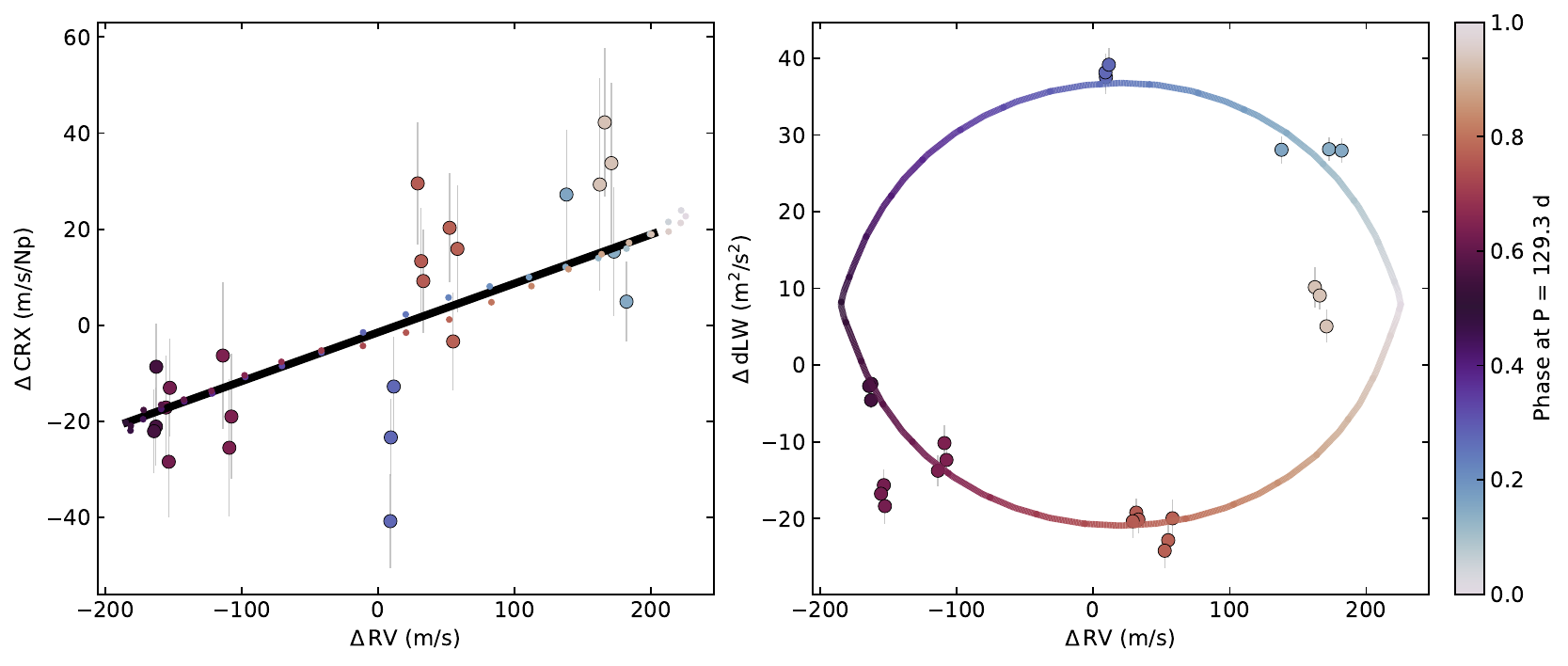}
  \caption{Comparison between the HARPS observations and the adopted NRO model. The points are observed HARPS measurements colour-coded by fitted NRO phase.
    \textit{Left:} Observed $\Delta{\rm CRX}$ versus $\Delta{\rm RV}$ ($r=0.754$, $p=2.1\times10^{-5}$). The small dots show the simulated values along the ascending and descending phases, together with a black fit to the simulations. The model produces a positive CRX--RV correlation but underpredicts the observed CRX amplitude; no independent CRX scaling is applied. \textit{Right:} $\Delta{\rm dLW}$ versus $\Delta{\rm RV}$. The dLW loop is shown after applying the separate dLW scale factor $f_{\rm dLW}=0.235$.
  }
  \label{fig:nro_lissajous}
\end{figure*}

This is illustrated in Fig.~\ref{fig:nro_lissajous}. For CRX, we did not apply an independent amplitude rescaling because the slope of the CRX--RV relation is one of the key physical diagnostics of the model. The synthetic line therefore captures the sign and approximate morphology of the observed relation but remains too shallow. For dLW we followed \citet{2024A&A...689A..91S} and allowed a separate multiplicative scale factor because \texttt{serval} dLW amplitudes are sensitive to the template spectrum and can differ between separate reductions. With a scale factor of $f_{\rm dLW}=0.235$, the synthetic dLW loop has a peak-to-peak amplitude of 57.7\,m$^2$\,s$^{-2}$, close to the observed value of 63.3\,m$^2$\,s$^{-2}$.

A single $(\ell,m)=(1,+1)$ NRO mode can reproduce the RV period and amplitude of the HARPS data, and it naturally produces a positive RV--CRX relation. This makes the NRO hypothesis physically plausible and important to consider. At the same time, the model does not quantitatively reproduce the observed CRX/RV amplitude ratio, and the raw dLW amplitude requires the same type of post-processing scale factor discussed by \citet{2024A&A...689A..91S}. Given the simplicity of our single-mode, velocity-only model, these amplitude differences should not be over-interpreted. On the basis of the current single-mode calculation, NROs cannot be ruled out, but neither can they be claimed to provide a complete explanation of the 128.5\,d signal.

\subsection{Manifestation of a magnetic field
\label{S_activity}}

Another activity indicator available from the HARPS spectra that shows some relation to the observed RV variations is the Mount-Wilson-like $S_{\rm HK}$ index ($r=-0.67$, $p=3.4\times10^{-4}$). However, it shows no periodicity similar to that observed in the RVs, and in fact no significant periodic signal at all. It therefore indicates erratic variations in the activity indicator alongside the varying RVs.

As the ASAS and ASAS-SN photometric data provide no indication of the presence of spots, we followed the findings of \citet{2013A&A...552A.103R}, who showed that the amplitude of the RV signal caused by the Zeeman effect can be comparable to that caused by temperature contrast (a spot magnetic field of $\sim$1000\,G can produce a similar RV amplitude to a spot temperature contrast of $\sim$1000\,K), and that the RV signal caused by cool and magnetic spots increases with wavelength, in contrast to the expectation from temperature contrast alone. We note that this is indeed the case for the chromatic CRX index of HD 102272. In fact, this finding was already invoked by \citet{2022A&A...666A.143K} to explain the positive RV--CRX correlation observed in AD Leo.

Unfortunately, no measurements of the strength of the surface magnetic field are available for our target. In general, slowly rotating, large G- and K-type giants are not expected to exhibit strong surface magnetic fields. Nevertheless, several examples of giants with measurable surface magnetic fields are known. EK Eri, with a relatively strong magnetic field of 100~G \citep{2008A&A...491..499A}, was found by \citet{2005A&A...444..573D} to show RV variations of about $100\ms$ with the rotation period and a positive correlation between RV and BIS. Similarly, Pollux ($\beta$ Gem), a slowly rotating giant with a detected magnetic field \citep{2009A&A...504..231A}, has been studied in a series of papers \citep{1993ApJ...413..339H, 1993PASP..105..825L, 2006ApJ...652..661R}. It was found to host a planetary-mass companion in a $589.7\pm3.5$\,d orbit, although its magnetic field varies with a rotation period of $660\pm15$\,d, close to that of the RV signal \citep{2021A&A...646A.130A}.

In search of traces of a magnetic field in the spectrum of HD 102272, and encouraged by the work of \citet{2014MNRAS.444.3592D}, we applied the simple magnetic field measurement method of \citet{1980ApJ...239..961R} to assess this possibility, at least qualitatively. As in \citet{2014MNRAS.444.3592D}, we used a pair of lines with high and low Landé g factors, as determined by \citet{1980ApJ...239..961R}. In the presence of Zeeman broadening, the width of a magnetically sensitive line is expected to be greater than that of the reference line.

\begin{figure}
    \centering
    \includegraphics[width=0.8\linewidth]{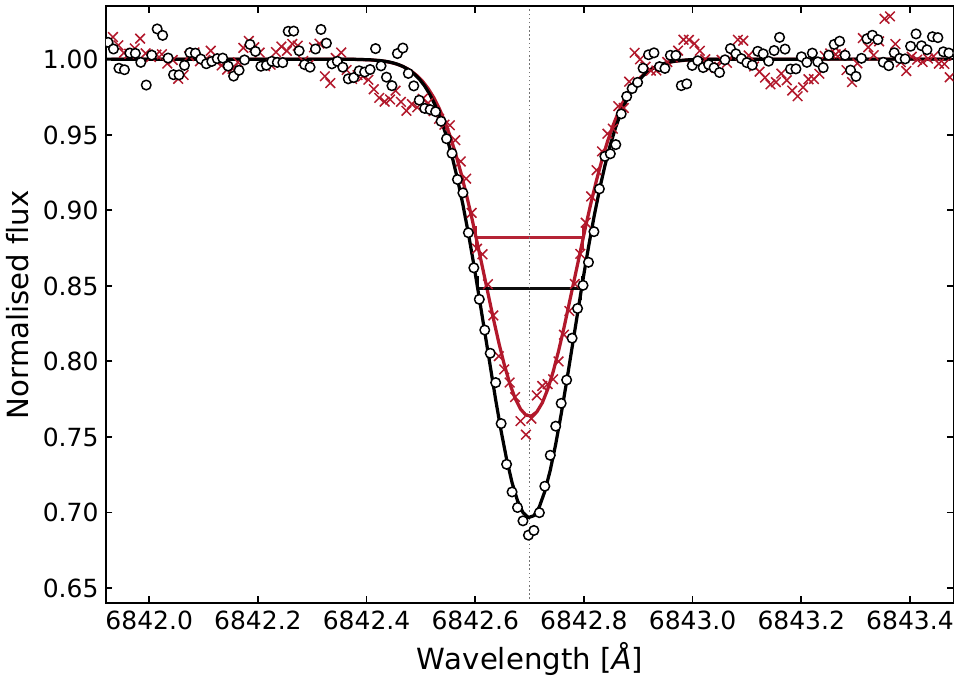}
    \caption{All 24-epoch HARPS co-added line profiles of the Fe\,{\sc i}~$\lambda$6842 and $\lambda$6810 high--low Land\'e pair in HD 102272. Red crosses (data) and the red curve (fit) show Fe\,{\sc i}~$\lambda$6842.7~\AA\ ($g_{\rm eff}=2.50$), while black open circles (data) and the black curve (fit) show Fe\,{\sc i}~$\lambda$6810.3~\AA\ ($g_{\rm eff}=0.86$), shifted into the $\lambda$6842~\AA\ wavelength frame for direct comparison. The horizontal bars indicate the fitted FWHM values: $8.63$\,km\,s$^{-1}$ for Fe\,{\sc i}~$\lambda$6842 and $8.36$\,km\,s$^{-1}$ for Fe\,{\sc i}~$\lambda$6810.}
    \label{fig:FeIcoadd}
\end{figure}

\begin{figure}
    \centering
    \includegraphics[width=0.85\linewidth]{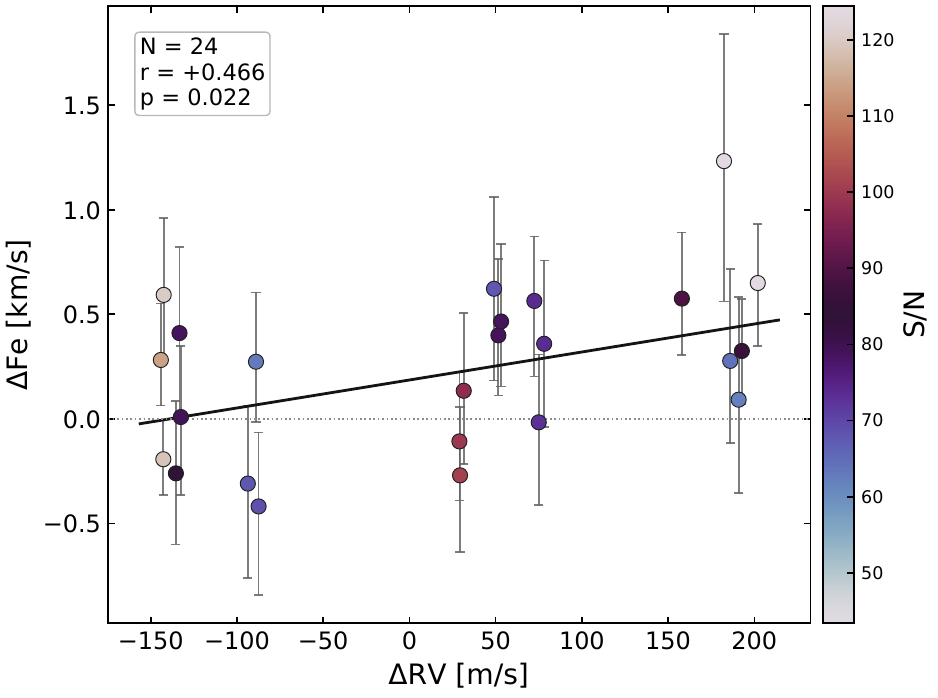}
    \caption{Relation between $\Delta{\rm Fe}$ and the RV variation of HD 102272, for the 24 HARPS epochs alone, with the weighted mean of that single dataset removed. Although it shows a weak statistically insignificant correlation, it is intriguing.}
    \label{fig:FeIvsRV}
\end{figure}

We selected the Fe\,{\sc i} line $\lambda$6842\,\AA\ (Landé g factor of 2.5) and the Fe\,{\sc i} line $\lambda$6810\,\AA\ (Landé g factor of 0.86). In Fig.~\ref{fig:FeIcoadd}, the magnetically sensitive Fe\,{\sc i} line $\lambda$6842\,\AA\ appears broader, although the two lines also differ in strength. Therefore, we used only the variations of their width difference.
To quantify this broadening, we measured the FWHM difference (in km\,s$^{-1}$) between the two lines:
$\Delta{\rm Fe}$ is defined as FWHM(Fe\,{\sc i}~$\lambda$6842)\,$-$\,FWHM(Fe\,{\sc i}~$\lambda$6810).
In Fig.~\ref{fig:FeIvsRV}, we present the relation between this spectral-line-width difference, $\Delta{\rm Fe}$, and the RVs for all 24 epochs of HARPS data. Although the correlation is weak and statistically insignificant ($r=+0.47$, $p=0.022$), the relation between $\Delta{\rm Fe}$ and RV is nevertheless intriguing. In Fig.~\ref{fig:activity_matrix}, we also show how $\Delta{\rm Fe}$ correlates with the other activity indicators for HD 102272 in the HARPS spectra. Interestingly, it shows statistically significant correlations with CRX ($r=+0.57$, $p=0.004$) and the Mount-Wilson-like $S_{\rm HK}$ index ($r=-0.59$, $p=0.002$).

\begin{table*}
\centering
\caption{Summary of $\Delta{\rm Fe}$ co-added for all the epochs, $\Delta{\rm Fe}$--RV and CRX--RV correlations for  selected giant stars.}
\label{tab:deltafe_crx_summary}
\begin{tabular}{lccccccc}
\hline\hline
Star
& \makecell{$N$\\$\Delta{\rm Fe}$}
& \makecell{$\Delta{\rm Fe}_{\rm coadd}$\\$[{\rm km\,s^{-1}}]$}
& \makecell{$r$\\$\Delta{\rm Fe}$--RV}
& \makecell{$p$\\$\Delta{\rm Fe}$--RV}
& \makecell{$N$\\CRX}
& \makecell{$r$\\CRX--RV}
& \makecell{$p$\\CRX--RV} \\
\hline
HD 102272 & 24  &  0.262  &  0.466 & 0.022 & 24  &  0.745 & $<0.001$ \\
HD 5891   & 25  &  0.207  & -0.265 & 0.200  & 25  &  0.840 & $<0.001$ \\
HD 4313   & 40  & -0.222  &  0.094 & 0.563  & 40  &  0.372 & 0.0181 \\
HD 175541 & 76  &  0.006 & -0.103 & 0.378  & 76  &  0.285 & 0.0124 \\
HD 11977  & 280 & -0.207  & -0.164 & 0.006 & 290 & -0.424 & $<0.001$ \\
HD 100655 & 42  & -0.057 & -0.102 & 0.522  & 42  & -0.768 & $<0.001$ \\
\hline
\end{tabular}
\end{table*}

\section{Discussion}

The presence of a low-mass companion, such as an exoplanet orbiting a star, manifests itself in stellar spectra through Doppler shifts of the spectral lines. Several phenomena associated with stellar activity may periodically modify spectral-line profiles, shifting their centres and thereby mimicking Doppler shifts. This is the case for red giants, which are known to exhibit intrinsic photometric \citep{1933BHarO.893...19O, 1954AnHar.113..189P, 1963AJ.....68..253H} and various types of spectral variability \citep{1989ApJ...343L..21W, 1994ApJ...432..763H}.

Short-period RV variations in giants caused by $p$-mode oscillations (\citealt{KjeldsenBedding1995, 2013MNRAS.430.2313C}), multimodal oscillations (\citealt{2000ApJ...532L.133B}), granulation-induced 'flicker' (\citealt{2017A&A...605A...3C, 2019ApJ...883..195T}), or low-amplitude NRO (mixed modes; \citealt{2001MNRAS.328..601D, 2006A&A...458..931H, 2009Natur.459..398D}), with typical timescales ranging from hours to days, generally remain unresolved in low-cadence observations aimed at detecting companions. They contribute additional uncertainty, known as jitter, to RV measurements, preventing the conclusive detection of very low-mass companions. Like solar-type $p$-mode (radial) oscillations \citep{KjeldsenBedding1995, 2013MNRAS.430.2313C}, they are also readily observable in high-precision photometric time-series measurements. They have been extensively studied using data from CoRoT \citep{2006ESASP1306...33B}, \textit{Kepler} \citep{2010PASP..122..131G}, and TESS \citep{2015JATIS...1a4003R}, leading, for instance, to precise mass determinations for many stars \citep{2009Natur.459..398D, 2010ApJ...713L.176B, 2010A&A...522A...1K, 2011MNRAS.414.2594H, 2026MNRAS.548ag671S}.

Long-period RV variations in red giant stars pose a more serious problem for planet searches, as they may lead to false detections of low-mass companions. Although the origin of these variations is unclear, several processes are usually invoked.

One obvious process that may lead to an erroneous interpretation of RV variations in giants is the rotation of star spots across the stellar disk. Spots can affect the spectral-line profiles of (magnetically) active stars and mimic periodic RV variations caused by orbiting companions \citep{Vogt1987, Walker1992, SaarDonahue1997, 2002AN....323..392H}. Such spot-induced variations would have a period similar to the stellar rotational period and would persist over the lifetime of the spot(s). They would also induce periodic brightness variations on similar timescales. Other processes are related to various types of intrinsic stellar variability, including pulsations (radial pulsations are not expected to cause these variations in red giants such as HD 102272, as their periods are too short; \citealt{1972ApJ...171...93C, 1993ApJ...413..339H}).

Oscillatory convective modes, non-adiabatic g-modes present in luminous stars such as red giants with $\log L/L_\odot \geq 3$, were proposed by \citet{2015MNRAS.452.3863S}. They were also invoked by \citet{2020MNRAS.492.1348T} to explain the nature of a similar phenomenon: the enigmatic long secondary-period photometric variations of asymptotic giant branch stars, as well as those of luminous red giant stars (K5--M) near the tip of the first giant branch, brighter than $\log L/L_\odot \sim 2.7$. These variations were first identified in data from the Massive Compact Halo Objects project \citep{1999IAUS..191..151W} and the Optical Gravitational Lensing Experiment \citep{2007ApJ...660.1486S, 2009AcA....59..239S, 2011AcA....61..217S, 2013AcA....63...21S}. According to \citet{2021ApJ...911L..22S}, the alternative explanation is binarity with low-mass objects.

Another possibility expected to cause large, long-period RV variations in giants is NRO \citep{1996PASP..108..839H, 1999MNRAS.304..109H}. To explore this possibility, \citet{2024A&A...689A..91S} developed a code that simulates the effect of NRO on high-resolution spectra. Their results show that the model reproduces the behaviour of the CRX and dLW, the stellar activity indicators provided by \texttt{serval}. \citet{2024A&A...689A..91S} applied the code to the interpretation of the RV variations of a putative brown dwarf orbiting the cluster giant NGC 4349 No. 127.

In the case of HD 102272, short-period oscillations contribute to the jitter, whose amplitude was determined from the more numerous HRS data to be $\sim$17\ms, in good agreement with \citet{KjeldsenBedding1995}. Their estimated period of $\sim$5 hours is not resolved by our observations, which are typically separated by several weeks.

The maximum rotational period of HD 102272 is estimated to be $193\pm98$\,d. In the absence of a photometric signal in the nearly contemporaneous ASAS photometric data (down to 0.02\,mag), the absence of a correlation or periodic signal in H$\alpha$ (HRS and HARPS), and in view of the positive RV--CRX correlation (HARPS, \texttt{serval}), a spot rotating with the star may be excluded. To account for the observed RV variations, a hypothetical spot would have to cover about 12$\%$ of the stellar surface \citep{2002AN....323..392H}, causing a photometric variation of about 0.11\,mag, which would be easily detectable even with the available ASAS photometry.

We also considered Rossby modes ($r$-modes), which are observed in many \textit{Kepler} stars \citep{Saio2018}. Their periods are tied to the stellar rotation period, and they can produce periodic RV variations \citep{Lanza2019}. With $P_{\rm rot}\lesssim193$\,d, they could, in principle, account for the 128.5\,d signal. However, such flows carry as much of the visible surface towards the observer as away from it, so they do not shift the spectral lines as a whole and can mimic an RV shift only by distorting the line profile. Based on modelling the line profiles following \citet{Lanza2019}, we expect such a mode to produce a BIS variation larger than the RV variation itself. However, the HRS BIS shows no signal at the RV period, with an upper limit of $22\ms$ on its semi-amplitude, compared with $181\ms$ in RV. Therefore, an $r$-mode is an unlikely cause of the 128.5\,d signal.

With a relatively low luminosity of $\log L/L_\odot = 1.63\pm0.12$, HD 102272 is apparently insufficiently evolved to be seriously considered as a star exhibiting a long secondary period caused by oscillatory convective modes. With $R_\star = 8.0\pm2.1\,R_\odot$, HD 102272 is much smaller than $\sim$21\,$R_\odot$, below which \citet{2021ApJS..256...10D} found planet candidates around giants spanning a wide range of orbital periods, whereas the doubtful cases involve larger stars with orbital periods of 300--800\,d.

Since there is no correlation between RV and BIS, DRS FWHM, DRS contrast, or dLW, and no periodic signal similar to that in RV is present in BIS, our Doppler interpretation is justified. No indication of a spot rotating with HD 102272 is present in the data: there is no photometric variability with a periodicity similar to that of the RV variations, nor is there any periodic signal in $S_{\rm HK}$ or H$\alpha$. The observed RV variations show a stable amplitude and phase over 15 years. Their amplitude is $\sim$40 times larger than the estimated amplitude of the $p$-mode oscillations, and their period is about 600 times longer than the $\sim$5-h $p$-mode period. The $\sim$128\,d period is present in the combined data as well as in all three seasons separately.

Dynamical fitting results in a stable two-planet solution, with a planet of $m\sin i \approx 4.52$\Mjup\ in an $a \approx 0.501$\,au ($e \approx 0.031$) orbit and a candidate companion of $m\sin i \approx 1.25$\Mjup\ further out, in an $a \approx 2.94$\,au ($e \approx 0.23$) orbit. We also note that, after fitting out the first and second Keplerian orbits, no similar residual signals are present in the RV periodogram.

The main source of doubt is the correlation between RV and CRX and between RV and $S_{\rm HK}$, as well as the presence of a similar periodic signal in CRX and dLW (DRS FWHM and contrast). In fact, the strong RV--CRX correlation, together with a statistically significant period similar to that in the RVs in the HARPS data for HD 102272, makes it an even more extreme example of a possible NRO candidate than the putative brown dwarf orbiting the cluster giant NGC 4349 No. 127 considered by \citet{2024A&A...689A..91S}.

The RV--CRX correlation arises when the measured RVs show a chromatic dependence, increasing or decreasing with wavelength (i.e. with echelle order). When such a correlation is observed, it is typically negative, which is a manifestation of a spot rotating with the star \citep{2018AandA...609A..12Z}. In their paper, \citet{2025A&A...696A..27J} present an analysis of 215 M dwarfs observed with the Calar Alto high-Resolution search for M dwarfs with Exoearths with Near-infrared and optical \'Echelle Spectrographs (CARMENES) and find 39 stars ($18\pm3$\%) with a strong-to-moderate CRX--RV correlation, of which 13 ($6\pm2$\%) show a linear relationship, all with negative gradients.

We reached a similar conclusion when searching the HARPS public database \citep{2024AandA...683A.125P} for RV--CRX correlations among red dwarfs. We found 96 M dwarfs (defined by $\log g>4.5$ and $2380\,\mathrm{K}\leq T_{\rm eff}\leq3850\,\mathrm{K}$, with at least 20 RV and CRX epochs), of which only seven ($7\pm3$\%) showed a statistically significant ($p<0.02$) correlation between RV and CRX. Of these, only one, GJ 606, showed a strong positive correlation ($r=0.62$, $p=0.001$).

To assess how common CRX--RV correlations are among giants, and whether HD 102272 is exceptional, we examined the occurrence of correlations between CRX and RV in giant stars using the public HARPS data from \citet{2024AandA...683A.125P}. Among 529 giant stars with $\log g < 3.5$, we identified 65 with more than 20 RV and CRX measurements in total (after removing obvious outlier points). Of these, 27 ($42\pm8$\%) show a statistically significant ($p<0.02$) correlation between CRX and RV. Interestingly, this is a much higher fraction than in the case of M dwarfs in either the CARMENES sample or the HARPS public database. Even more interestingly, 18 of these 27 stars show a negative correlation and nine a positive one. Eight known planetary-host giants show negative CRX--RV correlations in the HARPS database \citep{2024AandA...683A.125P}. Among the nine stars showing a positive CRX--RV correlation, which appears to occur quite frequently (in $33\pm11$\% of cases of statistically significant CRX--RV correlations among giant stars with $\log g < 3.5$), we identified four known planetary-candidate hosts: HD 175541, HD 4313, HD 5891, and HD 102272, discussed here. A summary is given in Table \ref{tab:deltafe_crx_summary}.

It appears that, in giant stars ($\log g < 3.5$), the RV--CRX correlation is more common than in M dwarfs, which are known to exhibit magnetic activity and rotate more rapidly. Moreover, positive RV--CRX correlations are observed in giants, unlike in M dwarfs.

The positive CRX--RV correlation may be a manifestation of NRO \citep{2024A&A...689A..91S} or the Zeeman effect \citep{2013A&A...552A.103R}. To explore the former possibility, we examined the simulation model of \citet{2024A&A...689A..91S}, who used NRO as a plausible explanation for the RV variations of NGC 4349 No. 127. We managed to reproduce the positive CRX--RV correlation and its phase in the simulations (Fig.~\ref{fig:nro_lissajous}), but failed to reproduce the CRX amplitude at the same time. Therefore, the NRO hypothesis explains the RV variations in HD 102272 only qualitatively. Quantitatively, however, it accounts for only a fraction of the observed CRX gradient (Table \ref{tab:nro_amplitudes}). We therefore consider it less likely than the planetary interpretation.

A positive CRX--RV correlation is not, however, proof that NRO is the origin of the observed RV variations. As noted by \citet{2022A&A...666A.143K}, the correlation may be either positive or negative for the same object (AD Leonis, an M3.0\,V star, in their case), depending on the instrument used and, apparently, on the wavelength range observed (CARMENES and HARPS in their case), and perhaps also on the time of the observations. As these authors state, such a change in the sign of the correlation is not necessarily unexpected, as it depends on which mechanism dominates: NRO or Zeeman broadening. It is, however, unclear how such effects could vary for the same star with time and wavelength range. Similar discrepancies were also reported for GJ 3379 \citep{2018AandA...609A..12Z} and K2-18 \citep{2022MNRAS.517.5050R}.

To explore the latter possibility (i.e. the Zeeman effect as a source of the observed positive CRX--RV correlation), we searched the available spectra of HD 102272 for signatures of magnetic field influence. Following the approach of \citet{1980ApJ...239..961R}, we compared the widths of the magnetically sensitive Fe\,{\sc i} line $\lambda$6842\,\AA\ and the reference Fe\,{\sc i} line $\lambda$6810\,\AA. To quantify this, we measured the difference in width between the two lines. We defined $\Delta{\rm Fe}$ as FWHM(Fe\,{\sc i}~$\lambda$6842)\,$-$\,FWHM(Fe\,{\sc i}~$\lambda$6810). We found that this quantity is very well correlated with CRX and $S_{\rm HK}$ (Fig.~\ref{fig:activity_matrix}), but shows no periodic signal similar to that present in the RVs (Fig.~\ref{fig:harps_diagnostic_periodograms}).

The $\Delta{\rm Fe}$--CRX correlation suggests that Zeeman broadening may be responsible for the observed chromaticity. Although this finding is certainly not proof that the CRX--RV correlation originates from the Zeeman effect, it casts doubt on the NRO hypothesis. We also note the intriguing correlation between $\Delta{\rm Fe}$ and the Mount-Wilson-like $S_{\rm HK}$ activity index.

One might speculate that, in the case of HD 102272, we observe NRO and the Zeeman effect at the same time, with both contributing to the observed chromaticity. However, in our opinion, the simplest interpretation (Occam's razor) is based on the assumption that the observed RV displacements are real and represent the Keplerian motion of low-mass companions, with some perturbations of generally unknown origin. These perturbations may be due to NRO (RV--CRX correlation and co-periodicity) or the Zeeman effect (indications of the presence of a magnetic field and its correlation with CRX). We also note that planet b, if indeed real, orbits HD 102272, an evolved giant with an extended convective atmosphere, at a distance of only 13.4\,$R_\star$, making this system a scaled-up version of a hot-Jupiter system. At that distance, the planet is likely to interact with magnetised hot bubbles that may be present for limited periods in its host's wind \citep{2007ApJ...659.1592S, 2025PASJ...77..863S}. Such an interaction might at least qualitatively explain the behaviour of $S_{\rm HK}$ (correlated with RV but not periodic). The involvement of a magnetic field in the explanation of the observed spectral variability of HD 102272 makes our conclusions somewhat consistent with those of \citet{2023A&A...679A..94D}.
Obviously, planet c needs confirmation, as only a fraction of its orbital phase is covered by our observations. Overall, HD 102272 appears to be an interesting object for testing various scenarios of long-term activity in red giants and warrants further observations.

\section{Conclusions \label{conclusions}}

The planetary-mass companion to the red giant HD 102272 was presented by \citet{Niedzielski2009a}, where the possible presence of another, more distant planetary-mass object in the system was also indicated. The two-planet solution was found to be unstable on long timescales by \citet{Antoniadou2016}, although possible stable configurations were also presented. Here, we present the results of an extended analysis based on a much larger number of RV observations obtained with HRS and archival HARPS data from \citet{2024AandA...683A.125P}, spanning over 15 years.

We present a dynamically stable two-planet solution in which a companion with $m\sin i = 4.52\pm0.35$\Mjup\ remains the most likely explanation for the 128.5\,d signal, while the outer companion proposed by \citet{Niedzielski2009a} is excluded. Instead, we find a lower-mass candidate companion, with $m\sin i = 1.25\pm0.34$\Mjup, in an 1824\,d orbit, which remains to be confirmed. Applying a GP analysis to the HARPS data, we exclude the possibility that the observed RV signal is caused by stellar activity alone.

We attempted to model the RV signal and the chromaticity (CRX) using NRO and \texttt{pyoscillot} \citep{2024A&A...689A..91S}, but failed to reproduce the CRX amplitude. However, we present an indication of the Zeeman effect as an alternative explanation for the positive RV--CRX correlation.

We also note, based on the public HARPS database, that positive RV--CRX correlations appear to be more common among giant stars than among M dwarfs. We found that $7\pm3$\% of M dwarfs show an RV--CRX correlation, a result similar to the $6\pm2$\% reported by \citet{2025A&A...696A..27J}; all but one of these correlations (that for GJ 606, i.e. $1\pm1$\% of the M dwarfs) are negative. In the case of giants, we found that $42\pm8$\% of stars show RV--CRX correlations, and $14\pm5$\% show a positive one.
We stress the need for further observations to study the system in more detail.

\section*{Data availability}

The radial velocities, bisector spans, and activity indices from HRS, presented in Table \ref{HET/HRS_data}, are available in complete form on Zenodo at
\href{https://doi.org/10.5281/zenodo.24943308}{doi:10.5281/zenodo.24943308}
\citep{Niedzielski2026_data}.

\begin{acknowledgements}

We thank the anonymous referee for comments that helped to improve this paper.

This paper is based on observations obtained with the Hobby--Eberly Telescope (HET), on observations made with the Italian Telescopio Nazionale Galileo (TNG) operated on the island of La Palma by the Fundaci\'on Galileo Galilei of the INAF (Istituto Nazionale di Astrofisica) at the Spanish Observatorio del Roque de los Muchachos of the Instituto de Astrof\'{\i}sica de Canarias, and on observations collected at the European Southern Observatory under ESO programmes 097.C-0090(A), 0100.C-0414(B), 0101.C-0232(A), and 0102.C-0338(C).

We thank the HET and IAC resident astronomers and telescope operators for their support.

The HET is a joint project of the University of Texas at Austin, the Pennsylvania State University, Stanford University, Ludwig-Maximilians-Universit\"at M\"unchen, and Georg-August-Universit\"at G\"ottingen. The HET is named in honour of its principal benefactors, William P. Hobby and Robert E. Eberly.

EV acknowledges support from the \textit{DISCOBOLO} project funded by the Spanish Ministerio de Ciencia, Innovaci\'on y Universidades under grant PID2021-127289NB-I00.

\texttt{IRAF} is distributed by the National Optical Astronomy Observatories, which are operated by the Association of Universities for Research in Astronomy, Inc., under cooperative agreement with the National Science Foundation.

This research has made use of the SIMBAD database, operated at CDS, Strasbourg, France. This research has made use of
NASA's Astrophysics Data System.

\end{acknowledgements}

\bibliographystyle{aa}
\bibliography{an2}

\begin{appendix}
\onecolumn

\section{HRS data}

\begin{table}[!ht]
\centering
\caption{HRS RVs and activity indicators. To be available in the electronic version only. The first 10 rows are presented.}
\label{HET/HRS_data}
\begin{tabular}{l cc cc cc cc}
\hline\hline
MJD & RV & eRV & BIS & eBIS & $I_{\mathrm{H}\alpha}$ & e$I_{\mathrm{H}\alpha}$ & $I_{\rm Fe}$ & e$I_{\rm Fe}$ \\
(d) & (m\,s$^{-1}$) & (m\,s$^{-1}$) & (m\,s$^{-1}$) & (m\,s$^{-1}$) & & & & \\ \hline
53042.48616 & -102.76 & 9.47 & -22.87 & 13.58 & 0.0360 & 0.0016 & 0.0133 & 0.0010 \\ 
53390.34541 & 128.65 & 10.62 & -4.74 & 31.00 & 0.0366 & 0.0016 & 0.0134 & 0.0011 \\ 
53724.43469 & -30.64 & 7.57 & -5.65 & 21.45 & 0.0363 & 0.0016 & 0.0133 & 0.0011 \\ 
53742.39915 & 118.87 & 6.04 & -36.35 & 19.23 & 0.0373 & 0.0016 & 0.0147 & 0.0011 \\ 
53758.35969 & 179.91 & 7.01 & 36.51 & 22.14 & 0.0365 & 0.0016 & 0.0133 & 0.0010 \\ 
53778.28903 & 111.89 & 7.34 & -13.66 & 16.79 & 0.0361 & 0.0016 & 0.0133 & 0.0010 \\ 
53835.15092 & -136.96 & 5.82 & 33.83 & 16.04 & 0.0378 & 0.0016 & 0.0132 & 0.0010 \\ 
53845.10808 & -119.18 & 6.24 & -35.32 & 17.58 & 0.0373 & 0.0016 & 0.0133 & 0.0010 \\ 
53867.23692 & 95.44 & 6.51 & -31.20 & 17.35 & 0.0367 & 0.0016 & 0.0145 & 0.0011 \\ 
53889.16768 & 180.94 & 6.84 & -4.21 & 17.24 & 0.0364 & 0.0016 & 0.0130 & 0.0010 \\ 
\hline
\end{tabular}
\end{table}

\section{Additional figures used in the paper}

\begin{figure}[ht!]
\sidecaption
   \includegraphics[width=12cm]{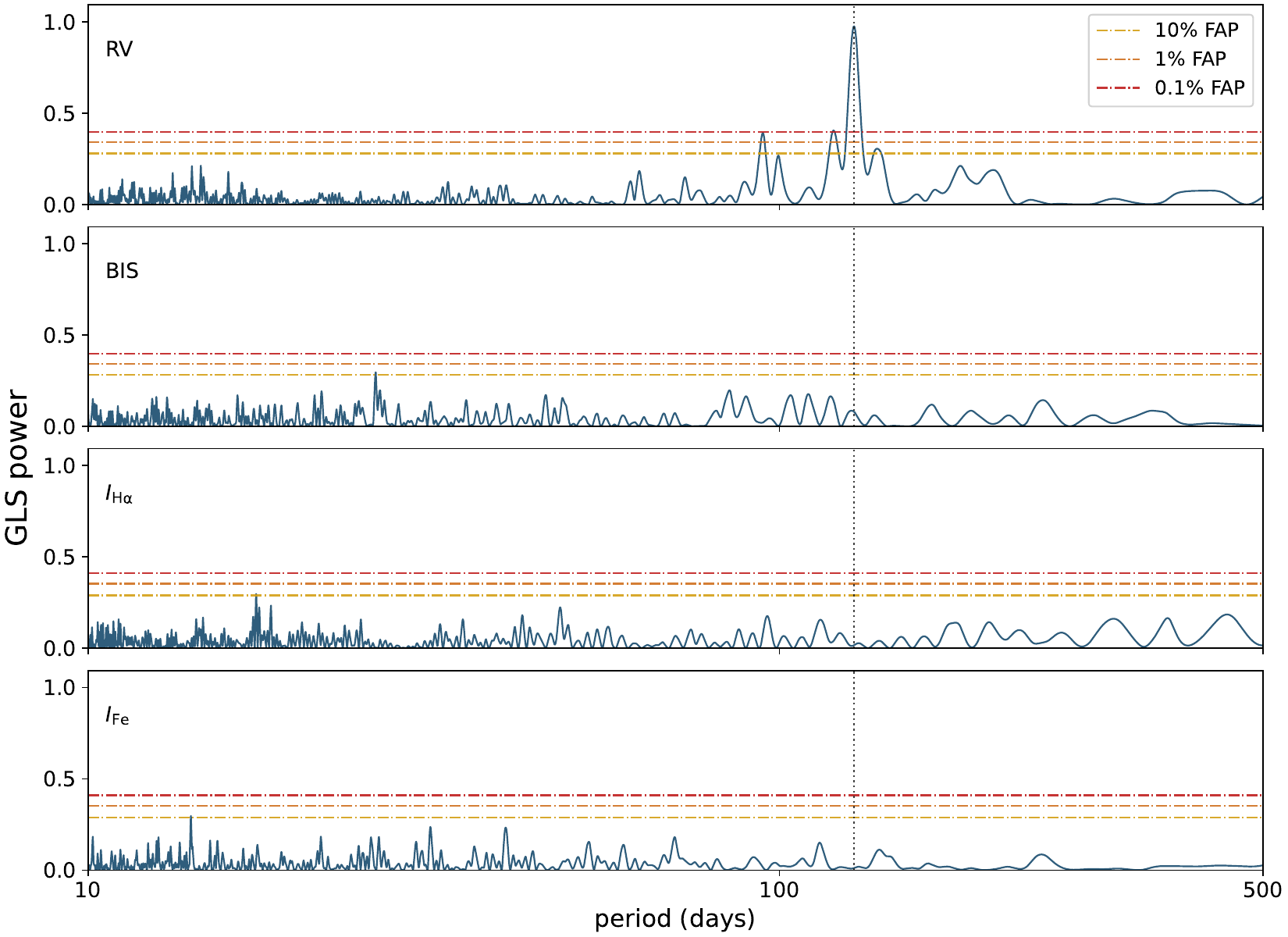}
   \caption{GLS periodograms of the HRS spectroscopic diagnostics. The RV period marked here corresponds to the most significant period we found in our RV datasets ($P\approx128$\,d).}
   \label{fig:het_diagnostic_periodograms}
\end{figure}

\begin{figure}[ht!]
\sidecaption
   \includegraphics[width=12cm]{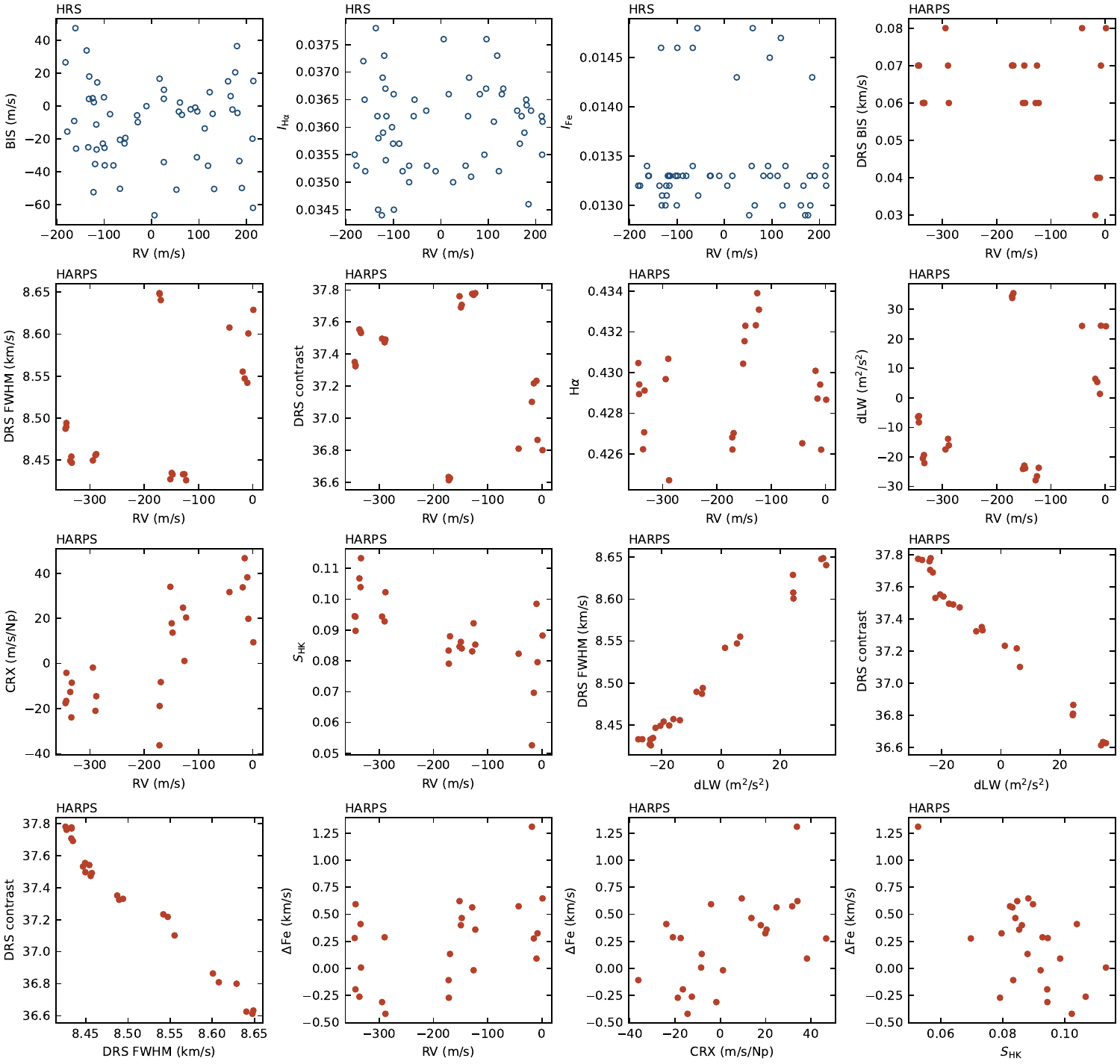}
   \caption{Scatter plots of the correlations of RV and various activity indicators. Open blue circles are the HRS data (58 epochs for BIS, 56 for $I_{\mathrm{H}\alpha}$ and $I_{\rm Fe}$) and the filled red circles are the 24 HARPS epochs. The Pearson $r$ and $p$ values are given in the text and in Fig.~\ref{fig:activity_matrix}.}
   \label{fig:activity_scatter}
\end{figure}

\begin{figure}[ht!]
\sidecaption
  \includegraphics[width=12cm]{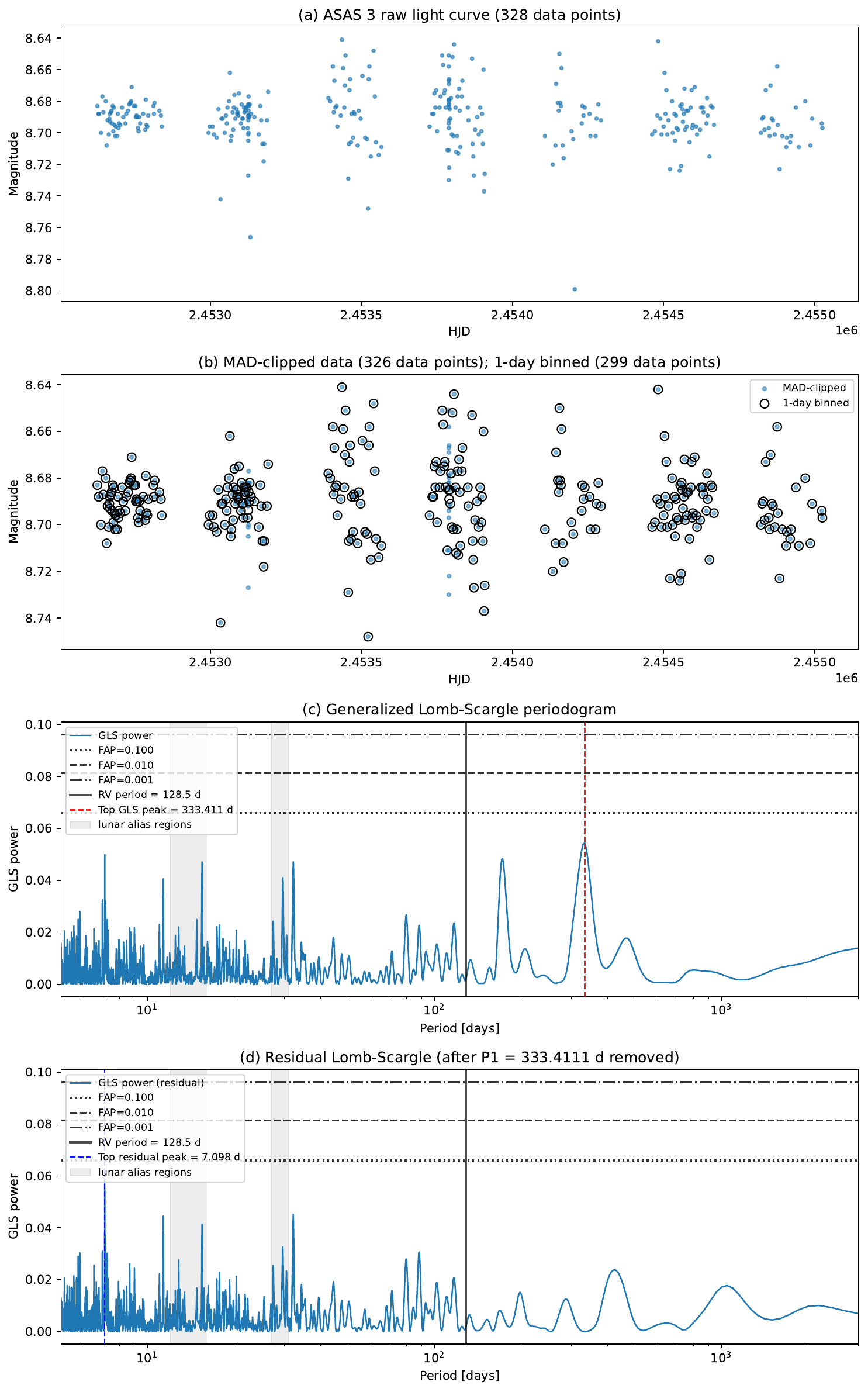}
   \caption{ASAS 3 photometric time-series analysis of \starHD. The observations here are in the $V$ filter, observed between December 2002 and July 2009. (a) Raw light curve consisting of 328 data points. (b) MAD-clipped data (326 data points) overplotted with 1-d binned data (299 data points). (c) GLS periodogram of the binned data. The top GLS peak is identified at $P = 333.411$\,d (red dashed line). The established RV period of 128.5\,d is indicated by the solid black line. Lunar alias regions are shaded in grey. (d) Residual GLS periodogram after pre-whitening the primary 333.411\,d signal.}
    \label{fig:asas3_analysis}

   \label{TimeseriesASAS3}
\end{figure}

\begin{figure}[ht!]
\sidecaption
  \includegraphics[width=12cm]{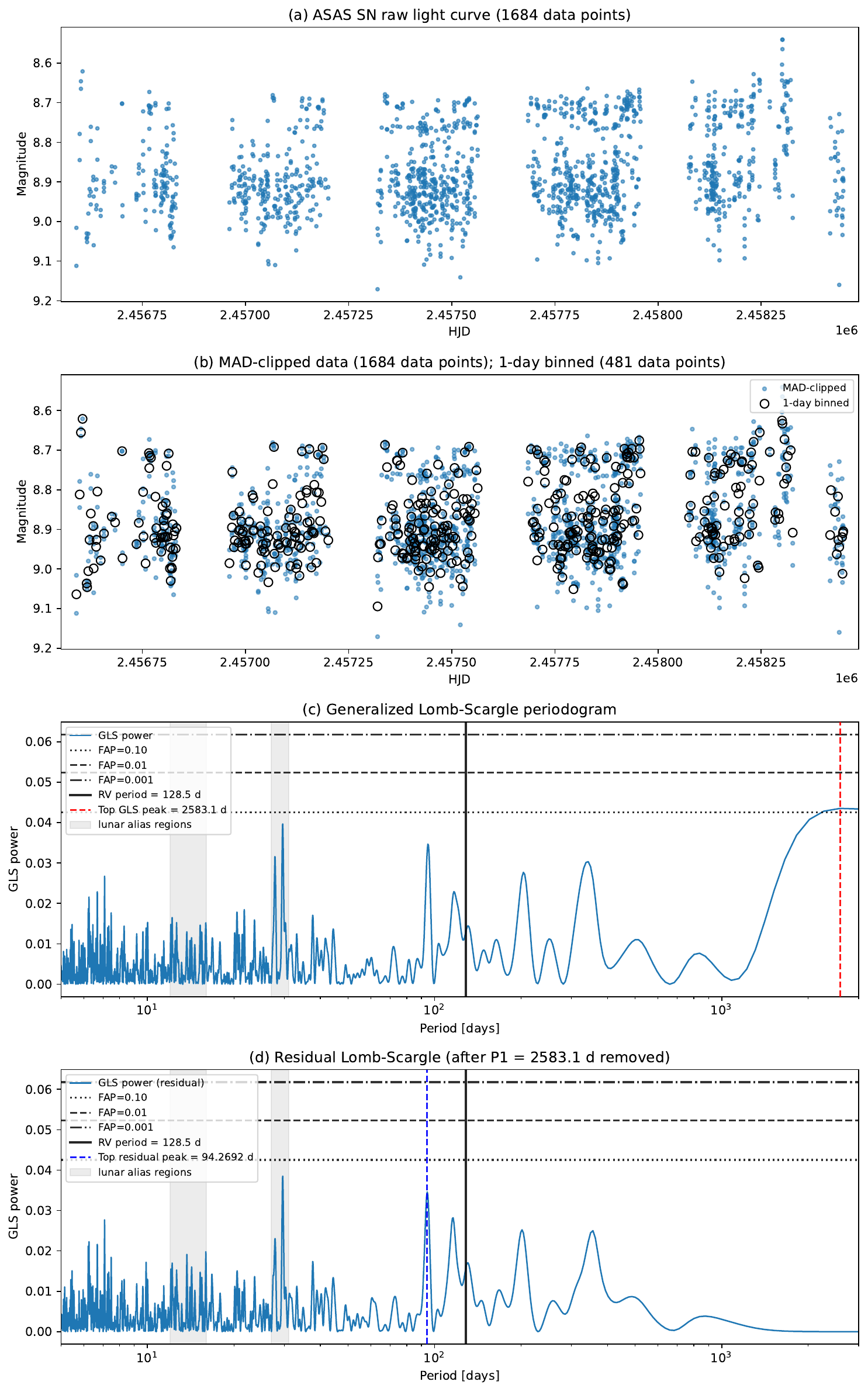}
   \caption{Same as Fig.~\ref{fig:asas3_analysis} but for ASAS-SN data collected between October 2013 and November 2018.}

   \label{TimeseriesASASSN}
\end{figure}

\begin{figure}[ht!]
\sidecaption
   \includegraphics[width=12cm]{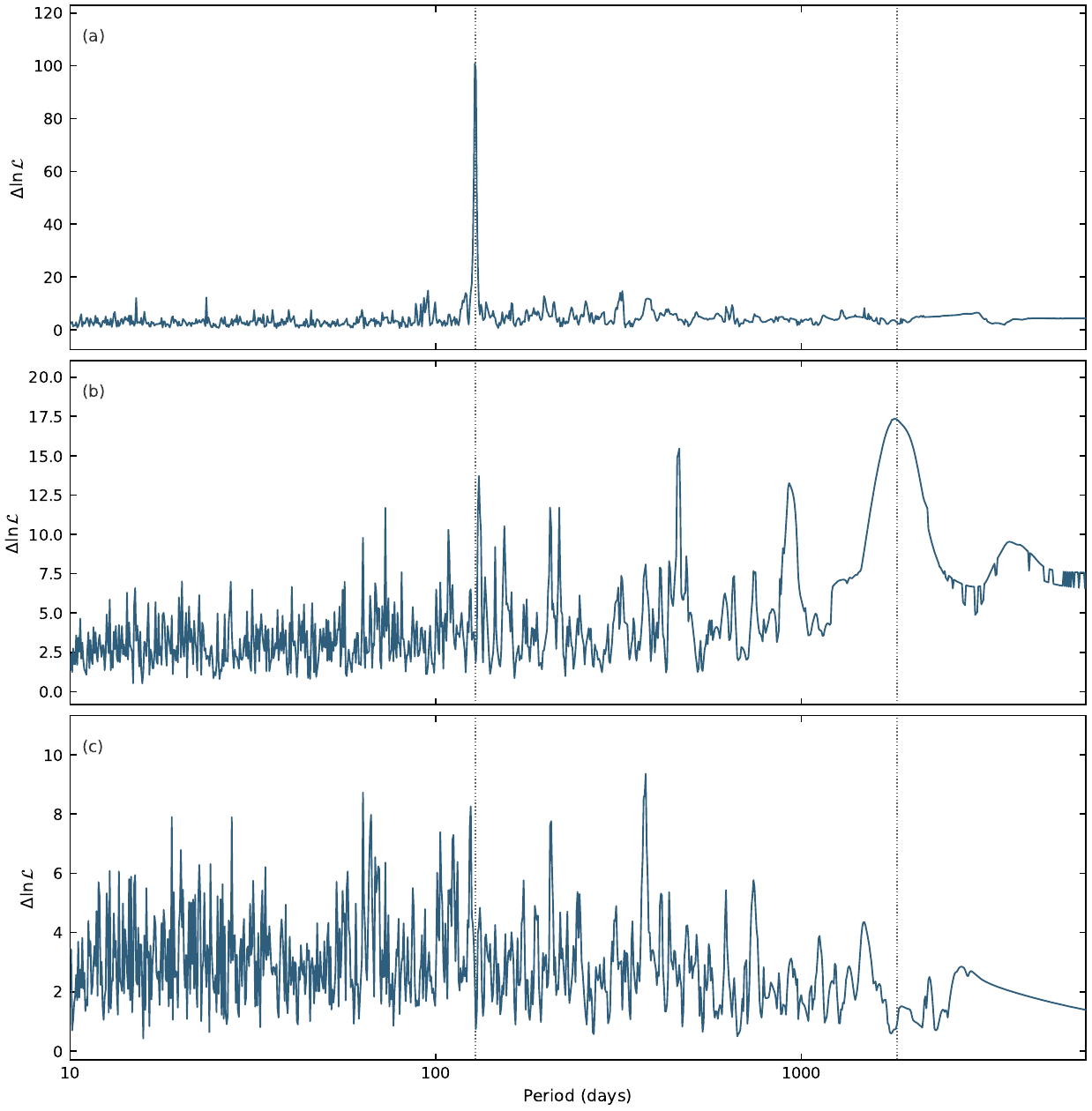}
   \caption{Keplerian periodograms of the RV data, for the same 65 nightly binned epochs and the same error model as Fig.~\ref{fig:master_peridogram}. At each trial period a full Keplerian ($K$, $e$, $\omega$, $M_0$) is fitted by maximum likelihood together with a zero-point offset and a jitter term for each instrument. The quantity plotted is the resulting improvement in log-likelihood over a model retaining the offsets and jitter terms alone. Panel (a) shows the periodogram for the original time series, panel (b) the residuals after the Keplerian of planet b has been removed, and panel (c) the residuals after both signals have been removed. The dotted vertical lines mark the fitted orbital periods of planets b and c from Table~\ref{tab:nbody_params}. They are only drawn here for reference. Unlike the GLS, this search does not assume the signal to be sinusoidal, which matters for the outer orbit, whose eccentricity is poorly constrained.}
   \label{fig:keplerian_peridogram}
\end{figure}

\begin{figure}[ht!]
 \sidecaption
   \includegraphics[width=12cm]{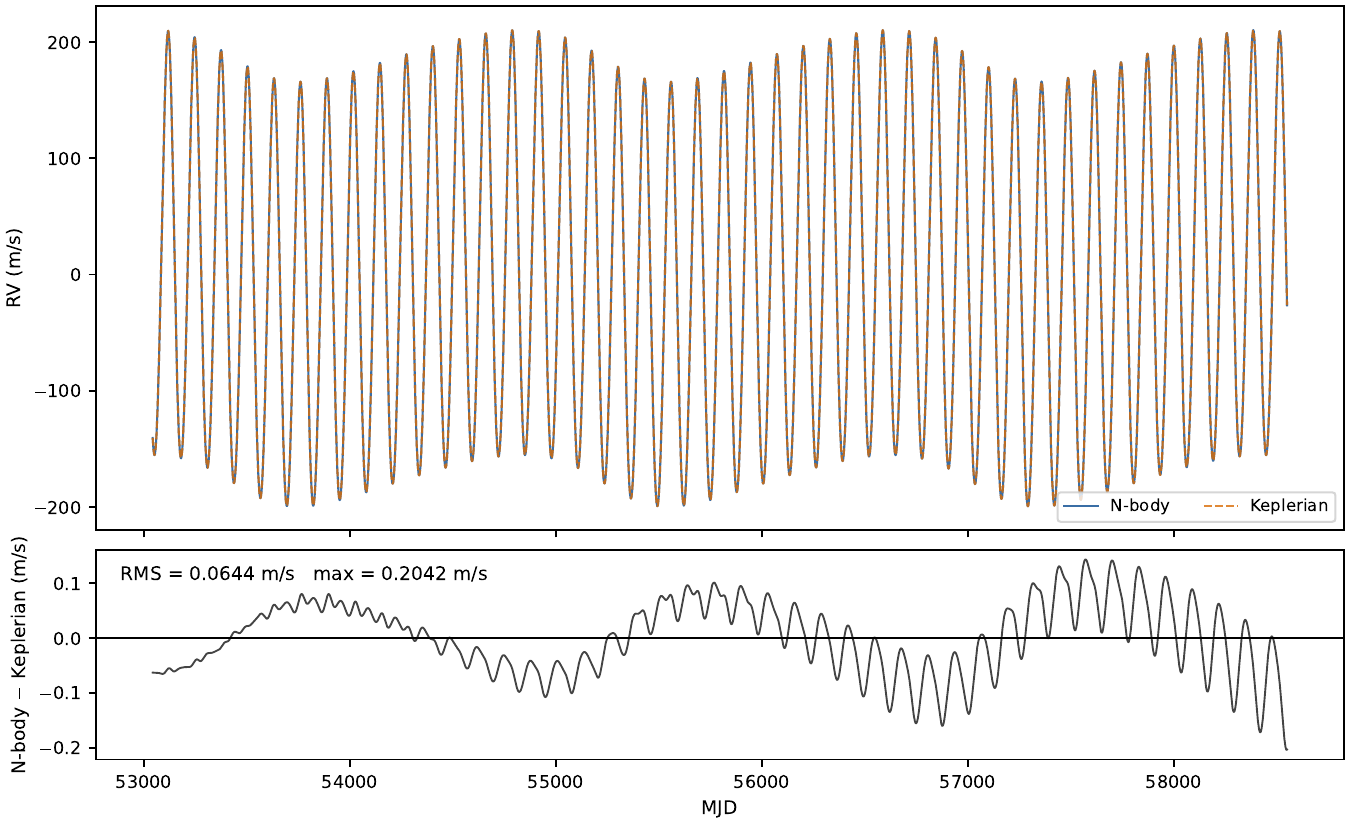}
   \caption{Comparison of the N-body model (solid) and the Keplerian (dashed) evaluated at the maximum-a-posteriori parameters. The difference between the two models has an rms of $0.230$\ms\ over a 15-yr baseline, which is more than two orders of magnitude lower than the highest fitted instrumental jitter.}
   \label{fig:kep_vs_nbody}
\end{figure}

\end{appendix}

\end{document}